\documentclass[pre,aps,onecolumn,superscriptaddress,longbibliography,nofootinbib]{revtex4-2}
\usepackage{amsmath,amssymb,amsthm,graphicx,bm}
\usepackage{float}
\usepackage[colorlinks=true,linkcolor=blue,citecolor=blue,urlcolor=blue]{hyperref}
\newcommand{\x}{\mbox{\boldmath$x$}}
\newcommand{\y}{\mbox{\boldmath$y$}}
\newcommand{\n}{\mbox{\boldmath$n$}}
\newcommand{\eps}{\varepsilon}
\newcommand{\p}{\partial}
\newcommand{\taue}{\bar\tau_{\rm EMFPT}}
\newtheorem{remark}{Remark}

\begin{document}

\title{Extreme narrow escape with a time-dependent degradation rate}

\author{F.~Paquin-Lefebvre}
\affiliation{Group of Data Modeling and Computational Biology, IBENS, \'Ecole Normale Sup\'erieure -- Universit\'e PSL, 75005 Paris, France}
\author{D.~Holcman}
\email{david.holcman@ens.fr}
\affiliation{Group of Data Modeling and Computational Biology, IBENS, \'Ecole Normale Sup\'erieure -- Universit\'e PSL, 75005 Paris, France}
\date{\today}

\begin{abstract}
We study the arrival time of the fastest among $N_0$ independent Brownian particles that reach a narrow absorbing window before being degraded, when the degradation rate $k(t)$ is uniform in space but can vary in time. We derive an exact integral representation of the conditional extreme mean first passage time in terms of the escape-time distribution without degradation. For a disk with particles released at the center and a rate $k(t)=Vt^\nu$ ($\nu>-1$), we obtain explicit asymptotic formulas in terms of parameters $R$, $D$, $\eps$, $V$, $\nu$ and $N_0$. The statistics are controlled by the killing time $t_k=(R^2/4DV)^{1/(\nu+2)}$, at which diffusion balances degradation, and by the ratio between $t_k$ and the mean time $R^2/(4D\log N_0)$ for the fastest. We identify three regimes. 1-When the degradation is weak, the fastest particle arrives long before the time $t_k$ and we find the time $R^2/(4D\log N_0)+ O((\log N_0)^{-(\nu+3)})$, so that the degradation ($\nu>0$) is practically invisible to the fastest particles. 2-At intermediate degradation, many particles still succeed, but the degradation removes part of the fast trajectories and delays the fastest arrival. 3-When the expected number of successful particles falls below one, conditioning on success selects the rare trajectories that reach the window before the degradation acts. The mean arrival time is then set by $t_k$ and becomes independent of $N_0$ and of the window size to leading order, and decreases with the degradation amplitude as $V^{-1/(\nu+2)}$. Consequently, at fixed initial population, the fastest arrival time is a non-monotonic function of the degradation amplitude, with a maximum where one successful particle is expected. We also compute the mean time of the first killing event, which decays algebraically as $N_0^{-1/(\nu+1)}$, and the probability that the first event is an escape rather than a killing, which is exponentially small in $(N_0V)^{1/(\nu+2)}$. Finally, the exact representation agrees with Brownian simulations within statistical error, and the asymptotic formulas within a few percent.
\end{abstract}

\maketitle

\section{Introduction}
Extreme events random statistics consist in estimating the long time for a particle among many to reach a defined small portion of the state space \cite{holcman2018asymptotics}. This concept was applied in the past decade to cellular activation processes that are triggered not by the bulk of a population of diffusing molecules but by the first few that reach a small target. The relevant time scale is then the mean arrival time of the fastest among $N_0$ independent searchers, which in a bounded domain with a narrow absorbing window decays as $1/\log N_0$ \cite{holcman2018asymptotics,basnayake2019asymptotic,lawley2020proba,schuss2019redundancy}. The fastest particles follow trajectories concentrated near the shortest paths from the source to the target \cite{basnayake2018extreme,basnayake2020cusp}, and their statistics have been calculated for extended initial distributions with an additional drift \cite{toste2021asymptotics}, and to particles switching between states \cite{toste2022switching} or diffusing on graphs and networks \cite{lawley2020PRevE}. For particles diffusing to multiple binding targets, previous work has
characterized which target is reached first by the fastest particle
\cite{lawley2022extreme} or by a single particle conditioned on arriving
quickly \cite{linn2024hitting}. Related results describe the fastest
arrivals when particles are injected progressively over time
\cite{grebenkov2025fastest,tung2025first,tung2025passage}. Efficient
algorithms have been further designed to accelerate simulations for multiple
targets and time-dependent injection without generating large ensembles of
trajectories \cite{akame2026accelerated}. Extreme first-passage computations have also been used to solve inverse
problems, inferring the molecular organization of targets that can explain the
fast calcium activation observed in cellular nanodomains such as dendritic spines \cite{basnayake2019fast}. In
this case, the fastest calcium ions to arrive trigger calcium amplification
through a mechanism called calcium-induced calcium release \cite{basnayake2019fast}. The large
number of copies of the same particle is therefore not wasteful but sets the speed of the response,
an idea known as the redundancy principle
\cite{schuss2019redundancy,basnayake2019fastestequals,paquin2022howlarge}.\\
In many molecular and cell biology situations, searchers are also degraded or captured before reaching their target: calcium ions are buffered or extruded \cite{sabatini2002life,scheuss2006nonlinear}, misfolded proteins are removed by degradation pathways
\cite{fredrickson2012selective,tsai2010unfolded}, while viral particles are cleared before reaching nuclear pores \cite{lagache2009}. Search processes with mortal or evanescent walkers have been studied in one dimension and for constant rates \cite{yuste2013mortal,meerson2015mortality}. For the fastest particles, the time to escape alive has been computed in an interval with point-sink killing fields \cite{toste2024pointsink}, and the number of copies needed to reach a target hidden behind a killing region has been estimated in two dimensions, where the optimal trajectories avoid the killing region \cite{paquin2022howlarge}. We recently analyzed extreme narrow escape with a degradation field that is constant in time and either uniform or localized in space \cite{paquin2026stress}. We showed that killing modifies the $1/\log N_0$ law through the probability of at least one success, deforms the optimal paths of the fastest particles, and reshapes the distribution of exit points.\\
The degradation machinery, however, is rarely active at a constant rate from the moment the particles are released. It may be recruited progressively (a rate increasing in time), or it may consist of an initial burst that relaxes (a rate decreasing in time). Here we study a degradation rate $k(t)$ that is uniform in space but varies in time. We focus on three questions: (i) which features of $k(t)$ control the arrival time of the fastest particle, (ii) how the classical $1/\log N_0$ law is modified, and (iii) whether the location of the first exit is affected.\\
The manuscript is organized as follows. In Sec.~\ref{sec:model} we present the model and derive exact integral representations of the conditional extreme mean first passage time (EMFPT) and of the mean time of the first killing event for an arbitrary integrable $k(t)$ in a general domain. In Sec.~\ref{sec:shorttime} we consider a disk with particles released at the center and a power-law rate $k(t)=Vt^\nu$, and derive the short-time success distribution and the escape probability. In section Sec.~\ref{sec:asymptotics}, we develop the asymptotic analysis, which reveals three regimes. In section Sec.~\ref{sec:final}, we study the influence of several parameters, while in Sec.~\ref{sec:numerics} we compare our formulas with stochastic simulations. We conclude in Sec.~\ref{sec:discussion}.
\section{Model and exact integral representation}\label{sec:model}
\subsection{Fokker--Planck equation with time-dependent killing}
\begin{figure}[H]
  \centering
  \includegraphics[width=0.5\textwidth]{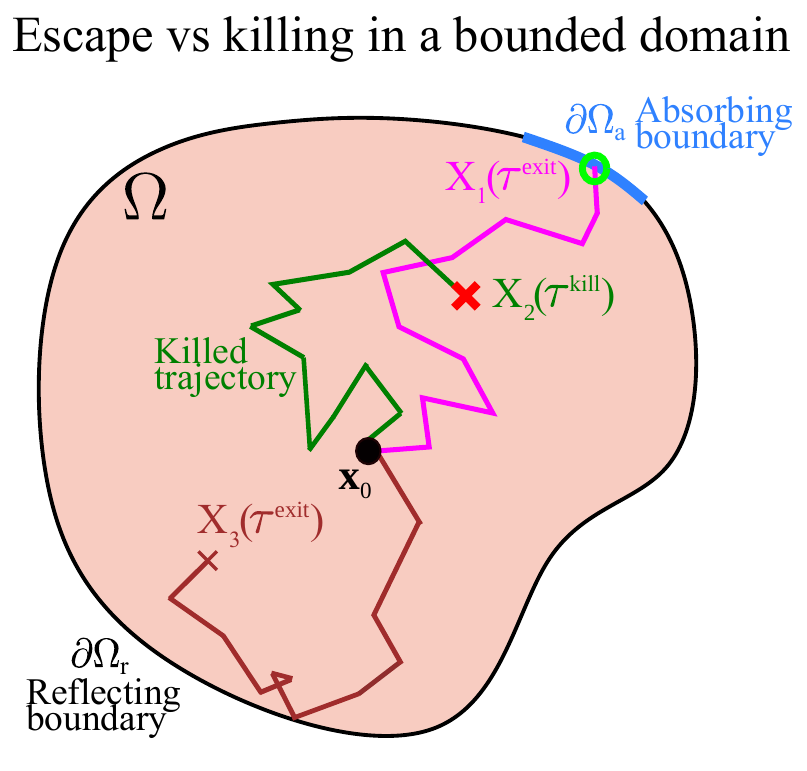}
  \caption{\textbf{Escape vs killing in a bounded domain.}
  Three random trajectories start at $\mathbf{x}_0$ in a domain $\Omega$, whose
  boundary consists of a reflecting part $\partial\Omega_{\rm r}$ and an
  absorbing part $\partial\Omega_{\rm a}$. Killing can occur anywhere in
  $\Omega$ (shaded). Trajectory $X_1$ (magenta) is the first to exit, reaching
  $\partial\Omega_{\rm a}$ at time $\tau^{\rm exit}$ (green circle). Trajectory
  $X_2$ (green) is killed inside $\Omega$ at time
  $\tau^{\rm kill} \le \tau^{\rm exit}$ (red cross). Trajectory $X_3$ (brown)
  has neither exited nor been killed by then, and $X_3(\tau^{\rm exit})$ marks
  its position when $X_1$ exits.}
  \label{fig:escape_vs_killing}
\end{figure}
We consider $N_0$ independent Brownian particles with diffusion coefficient $D$, all released at $\x_0$ in a bounded domain $\Omega\subset\mathbb{R}^2$. The boundary is decomposed as $\p\Omega=\p\Omega_a\cup\p\Omega_r$, where $\p\Omega_r$ is reflecting and $\p\Omega_a$ is a small absorbing window \ref{fig:escape_vs_killing}. Each particle is killed at the time-dependent rate $k(t)$, independently of its position. The density $p(\x,t\mid\x_0)$ of particles that are neither killed nor absorbed at time $t$ satisfies the Fokker-Planck equation (FPE)
\begin{align}
\frac{\p p}{\p t}(\x,t) &=D\Delta p(\x,t)-k(t)\,p(\x,t), \x\in\Omega,\ t>0, \label{eq:FPE}\\
p(\x,0\mid\x_0)&=\delta(\x-\x_0),  \x\in\Omega,\\
p(\x,t)&=0,  \x\in\p\Omega_a, \label{eq:BCa}\\
\n\cdot\nabla p(\x,t)&=0,  \x\in\p\Omega_r. \label{eq:BCr}
\end{align}
The cumulative killing
\begin{equation}\label{eq:K}
K(t)=\int_0^t k(s)\,ds
\end{equation}
is finite for every $t>0$.
\subsection{Factorization}
The solution of  \ref{eq:FPE} can be expressed in terms of $p_0(\x,t\mid\x_0)$ of \eqref{eq:FPE}--\eqref{eq:BCr} with $k\equiv0$:
\begin{equation}\label{eq:factor}
p(\x,t\mid\x_0)=e^{-K(t)}\,p_0(\x,t\mid\x_0)\,.
\end{equation}
Indeed, since $\p_t\big(e^{-K}p_0\big)=e^{-K}\big(D\Delta p_0-k(t)p_0\big)=D\Delta p-k(t)p$, the function \eqref{eq:factor} satisfies \eqref{eq:FPE}. The initial condition holds because $K(0)=0$, and the boundary conditions \eqref{eq:BCa}--\eqref{eq:BCr} are linear and do not involve time. \\
The flux with killing, $J(t\mid\x_0)=e^{-K(t)}J_0(t\mid\x_0)$, and the probability to escape alive before $t$ can be expressed as follows
\begin{equation}\label{eq:F}
F(t\mid\x_0)=\Pr\{\tau^e\le t,\ \tau^e<\tau^k\}=\int_0^t e^{-K(s)}J_0(s\mid\x_0)\,ds\,,
\end{equation}
where the flux density $j_0(\y,t\mid\x_0)=-D\,\n\cdot\nabla p_0$ through $\y\in\p\Omega_a$ without killing is used to define the total flux $J_0(t\mid\x_0)=\int_{\p\Omega_a}j_0\,dS_{\y}$, which is the density of the exit time $\tau^e$ while $F_0(t\mid\x_0)=\Pr\{\tau^e\le t\}=\int_0^tJ_0(s\mid\x_0)\,ds$ is the cumulative distribution.\\
Integrating by parts expresses $F$ directly in terms of the no-killing distribution, we obtain the expression
\begin{equation}\label{eq:F_byparts}
F(t\mid\x_0)=e^{-K(t)}F_0(t\mid\x_0)+\int_0^t k(s)\,e^{-K(s)}F_0(s\mid\x_0)\,ds\,.
\end{equation}
The escape probability, i.e.\ the probability to reach the window before being killed, is
\begin{equation}\label{eq:Pe}
P_e(\x_0)=F(\infty\mid\x_0)=\int_0^\infty e^{-K(t)}J_0(t\mid\x_0)\,dt=\mathbb{E}\big[e^{-K(\tau^e)}\big]\,.
\end{equation}
For a constant rate $k=V$, $P_e$ is the Laplace transform of the exit-time density at $V$. In general it is the expectation of the survival factor evaluated at the exit time.
\subsection{Distribution of the fastest successful particle}
The effective exit time of particle $i$ is $\tau_i=\tau_i^e$ if $\tau_i^e<\tau_i^k$ and $\tau_i=+\infty$ otherwise, and the first successful exit is $\tau^{\rm exit}=\min_i\tau_i$ \cite{paquin2026stress}. Since the particles are independent, the survival probability is
\begin{equation}\label{eq:survival_exit}
\Pr\{\tau^{\rm exit}>t\}=\big(1-F(t\mid\x_0)\big)^{N_0},\qquad \Pr\{\tau^{\rm exit}=\infty\}=\big(1-P_e(\x_0)\big)^{N_0}\,,
\end{equation}
and the density of the first successful exit is
\begin{equation}\label{eq:pdf_exit}
f_{\tau^{\rm exit}}(t)=N_0\,e^{-K(t)}J_0(t\mid\x_0)\big(1-F(t\mid\x_0)\big)^{N_0-1}\,.
\end{equation}
The probability that at least one particle succeeds is
\begin{equation}\label{eq:Q}
Q_{N_0}=1-\big(1-P_e(\x_0)\big)^{N_0}
\end{equation}
and the conditional EMFPT is the mean of $\tau^{\rm exit}$ given $\tau^{\rm exit}<\infty$:
\begin{equation}\label{eq:EMFPT_integral}
{\;\taue(N_0)=\int_0^\infty\frac{\Big(1-\int_0^te^{-K(s)}J_0(s\mid\x_0)\,ds\Big)^{N_0}-\big(1-P_e(\x_0)\big)^{N_0}}{Q_{N_0}}\,dt\;}
\end{equation}
Equation \eqref{eq:EMFPT_integral} holds in any dimension and any domain, and uses only the no-killing flux $J_0$ and the cumulative killing $K$. It is the starting point of the present asymptotic analysis.
\subsection{Exit-point distribution}
The joint density of the time and location of the first successful exit is $N_0\,e^{-K(t)}j_0(\y,t\mid\x_0)\big(1-F(t\mid\x_0)\big)^{N_0-1}$. Conditioning on $\tau^{\rm exit}=t$ gives the time exit density \cite{paquin2026stress}
\begin{equation}\label{eq:rho}
\rho(\y\mid t,\x_0)=\frac{e^{-K(t)}j_0(\y,t\mid\x_0)}{e^{-K(t)}J_0(t\mid\x_0)}=\frac{j_0(\y,t\mid\x_0)}{J_0(t\mid\x_0)}\,,
\end{equation}
which does not depend on $k$. A spatially uniform killing, even time-dependent, therefore changes when the fastest particle arrives but not where it exits. The exit-point distribution of the fastest is obtained by integrating \eqref{eq:rho} against \eqref{eq:pdf_exit}, so it is affected by killing only through the time at which $\rho$ is sampled. For a particle released at the center of a disk, $\rho$ is uniform on the window at every time \cite{paquin2026stress}, and the exit-point distribution is exactly the same as without killing.
\subsection{First killing event}\label{sec:firstkill}
The killing events also form an extreme statistics problem for the killing time $\tau^k_i$ of particle $i$. Particle $i$ is killed only if this occurs before its absorption, so we define $\tau^{\rm kill}_i=\tau^k_i$ if $\tau^k_i<\tau^e_i$ and $\tau^{\rm kill}_i=+\infty$ otherwise. The first killing is $\tau^{\rm kill}=\min_i\tau^{\rm kill}_i$. The density of killing events of a single particle is $k(t)$ times the survival probability $S(t\mid\x_0)=\int_\Omega p\,d\x=e^{-K(t)}\big(1-F_0(t\mid\x_0)\big)$, so the probability that a particle is killed before $t$ is
\begin{equation}\label{eq:Kc}
K_c(t\mid\x_0)=\int_0^t k(s)\,e^{-K(s)}\big(1-F_0(s\mid\x_0)\big)\,ds,\qquad K_c(\infty\mid\x_0)=1-P_e(\x_0)\,.
\end{equation}
Since all particle are independent, we have $\Pr\{\tau^{\rm kill}>t\}=\big(1-K_c(t\mid\x_0)\big)^{N_0}$, and the probability that no particle is ever killed is $P_e(\x_0)^{N_0}$. The mean time of the first killing, conditioned on at least one killing, is therefore
\begin{equation}\label{eq:MFPT_kill_integral}
{\;\bar\tau_{\rm kill}(N_0)=\int_0^\infty\frac{\big(1-K_c(t\mid\x_0)\big)^{N_0}-P_e(\x_0)^{N_0}}{1-P_e(\x_0)^{N_0}}\,dt\;}
\end{equation}
This is the counterpart of \eqref{eq:EMFPT_integral}, with $K_c$ replacing $F$ and $P_e$ replacing $1-P_e$. The competition between the two types of first events is quantified by the probability that the first event is an escape \cite{paquin2026stress},
\begin{equation}\label{eq:P_escape_first}
\Pr\{\tau^{\rm exit}<\tau^{\rm kill}\}=N_0\int_0^\infty e^{-K(t)}J_0(t\mid\x_0)\,S(t\mid\x_0)^{N_0-1}\,dt\,.
\end{equation}
These formula generalize the ones derived in \cite{lagache2009,holcman2015stochastic}
\section{Disk with a narrow window and power-law killing}\label{sec:shorttime}
\subsection{Geometry and killing rate}
From now on, the domain $\Omega=B_R(0)$ is a disk of radius $R$, the window $\p\Omega_a$ is an arc of length $2\eps\ll R$ centered at $\x_a=(R,0)$, and the particles are released at the center $\x_0=0$. We take a killing rate behaving as a power law
\begin{equation}\label{eq:kpower}
k(t)=V\,t^{\nu},\qquad V>0,\qquad \nu>-1,\qquad K(t)=\frac{V\,t^{\nu+1}}{\nu+1}\,.
\end{equation}
The case $\nu=0$ is the constant rate studied in \cite{lagache2009,paquin2026stress}; for $\nu\ne0$, $V$ has units of $[\text{time}]^{-(\nu+1)}$. The condition $\nu>-1$ is necessary for $K$ to be finite; for $\nu\le-1$ all particles are killed at $t=0^+$. We will show that, for large $N_0$, only the behavior of $k(t)$ as $t\to0$ enters the leading-order statistics, so that \eqref{eq:kpower} can be read as the short-time behavior of a general rate. We introduce the normalized parameters
\begin{equation}\label{eq:notations}
a=\frac{R^2}{4D},\qquad C=\frac{2D}{R^2\log(R/\eps)},\qquad Ca=\frac{1}{2\log(R/\eps)}\,.
\end{equation}
\subsection{Short-time flux and success probability}
For a narrow window, we recall that the no-killing flux at short time is \cite{paquin2026stress,basnayake2019asymptotic}
\begin{equation}\label{eq:J0short}
J_0(t\mid0)\approx\frac{1}{2\log(R/\eps)}\,\frac{1}{t}\,e^{-a/t},\qquad t\ll a\,,
\end{equation}
which follows from the inverse Laplace transform of $K_0\big(R\sqrt{q/D}\big)/\log(R/\eps)$. Inserting \eqref{eq:J0short} in \eqref{eq:F} gives
\begin{equation}\label{eq:Fg}
F(t\mid0)\approx\frac{1}{2\log(R/\eps)}\int_0^t\frac{e^{-g(s)}}{s}\,ds,\qquad g(s)=\frac{a}{s}+\frac{V\,s^{\nu+1}}{\nu+1}\,.
\end{equation}
The exponent $g$ is the sum of the diffusion effect decreasing in $s$, and of the cumulative killing, increasing in $s$. Its derivative $g'(s)=-a/s^2+Vs^\nu$ vanishes at the \emph{killing time}
\begin{equation}\label{eq:tk}
t_k=\left(\frac{a}{V}\right)^{\frac{1}{\nu+2}}=\left(\frac{R^2}{4DV}\right)^{\frac{1}{\nu+2}}\,,
\end{equation}
and the strength of the killing is measured by the ratio of diffusion to killing time (dimensionless parameter)
\begin{equation}\label{eq:Lambda}
\Lambda=\frac{a}{t_k}=\big(V\,a^{\nu+1}\big)^{\frac{1}{\nu+2}}=V^{\frac{1}{\nu+2}}\left(\frac{R^2}{4D}\right)^{\frac{\nu+1}{\nu+2}}\,.
\end{equation}
For $\nu=0$, $\Lambda=\tfrac12R\sqrt{V/D}$. For $t<t_k$, the exponent $g$ is decreasing and the integral in \eqref{eq:Fg} is dominated by its upper endpoint. Writing $s^{-1}e^{-g}=-\big[sg'(s)\big]^{-1}\frac{d}{ds}e^{-g}$ and integrating by parts twice gives
\begin{equation}\label{eq:Fshort}
F(t\mid0)\approx\frac{C\,t\,e^{-a/t-K(t)}}{1-(t/t_k)^{\nu+2}+t/a},\qquad 0<t<t_k\,.
\end{equation}
The term $(t/t_k)^{\nu+2}=k(t)t^2/a$ is the killing correction. The term $t/a$ is the first correction of the incomplete Gamma function, $\Gamma(0,z)=z^{-1}e^{-z}(1-z^{-1}+\dots)$. For $V=0$, \eqref{eq:Fshort} reduces to $F_0(t)\approx Cte^{-a/t}$ \cite{paquin2026stress}. For $t>t_k$, $g$ is increasing and $F$ saturates at $P_e$ through a saddle contribution centered at $t_k$.
\subsection{Computing the escape probability}
The escape probability \eqref{eq:Pe} depends on the full exit-time law. For a narrow window, the no-killing exit time is asymptotically exponential \cite{holcman2015stochastic}, $J_0(t\mid0)\approx\bar\tau_0^{-1}e^{-t/\bar\tau_0}$, with mean
\begin{equation}\label{eq:tau0}
\bar\tau_0=\frac{R^2}{D}\left(\log\left(\frac{R}{\eps}\right)+\frac54\right)\,.
\end{equation}
This value agrees with the escape probability $P_e=1/(1+V\bar\tau_0)$ obtained for a constant rate with the Neumann Green's function \cite{paquin2026stress}. Equation \eqref{eq:Pe} then gives
\begin{equation}\label{eq:Pe_general}
P_e\approx\frac{1}{\bar\tau_0}\int_0^\infty\exp\left(-\frac{t}{\bar\tau_0}-\frac{Vt^{\nu+1}}{\nu+1}\right)dt\,.
\end{equation}
We shall now explicit two limit cases. \\
\noindent\textbf{Weak killing}, $V\bar\tau_0^{\,\nu+1}\ll1$. Expanding $e^{-K}\approx1-K$,
\begin{equation}\label{eq:Pe_weak}
P_e\approx1-\Gamma(\nu+1)\,V\,\bar\tau_0^{\,\nu+1}\,.
\end{equation}
\noindent\textbf{Strong killing}, $t_k\ll\bar\tau_0$, i.e.\ $\Lambda\gg1$. The successful particles escape near the time $t_k$, where \eqref{eq:J0short} holds. Setting $s=t_k(1+u)$, we get
\begin{equation}\label{eq:gexp}
g\big(t_k(1+u)\big)=\Lambda\left[\frac{\nu+2}{\nu+1}+\frac{\nu+2}{2}u^2+\frac{(\nu-3)(\nu+2)}{6}u^3+O(u^4)\right]\,,
\end{equation}
and the Laplace method applied to $F(\infty\mid0)$ in \eqref{eq:Fg} gives
\begin{equation}\label{eq:Pe_strong}
P_e\approx\frac{1}{2\log(R/\eps)}\sqrt{\frac{2\pi}{(\nu+2)\Lambda}}\exp\left(-\frac{\nu+2}{\nu+1}\Lambda\right)\,.
\end{equation}
For $\nu=0$, \eqref{eq:Pe_strong} is the large-argument form of $K_0\big(R\sqrt{V/D}\big)/\log(R/\eps)$ \cite{paquin2026stress}.
\section{Asymptotic analysis of the extreme mean first passage time}\label{sec:asymptotics}
\subsection{Gumbel representation}
Our goal here is to obtain an asymptotic expression of the mean escape time for the fastest with killing, written in terms of the principal branch of the Lambert function $W(z)$, defined for $z>0$ as the solution of $W e^{W}=z$. For $N_0\gg1$ the integrand of \eqref{eq:EMFPT_integral} is negligible except at short times, where $(1-F)^{N_0}\approx\exp(-N_0F)$. The variable $Y=N_0F(\tau^{\rm exit}\mid0)/Q_{N_0}$, conditioned on success, is then asymptotically exponentially distributed with unit mean, so that $G=-\log Y$ follows a standard Gumbel law with mean $\mathbb{E}[G]=\gamma\approx0.5772$ (Euler's constant). Defining
\begin{equation}\label{eq:Psi}
\Psi(t)=-\log F(t\mid0)\,,
\end{equation}
we have $\Psi(\tau^{\rm exit})=\log(N_0/Q_{N_0})+G$. Using the short-time form \eqref{eq:Fshort}, $\Psi$ is explicit for $0<t<t_k$,
\begin{equation}\label{eq:Psi_explicit}
\Psi(t)=\frac{a}{t}+\frac{V\,t^{\nu+1}}{\nu+1}-\log\left(C\,t\right)+\log\left(1-\left(\frac{t}{t_k}\right)^{\nu+2}+\frac{t}{a}\right).
\end{equation}
The first term is the diffusive cost of reaching the window in a time $t$, the second is the cumulative killing $K(t)$, and the last two come from the algebraic prefactor of $F$. Its derivative is given in \eqref{eq:Psiprime} below. The characteristic time $t_{N_0}$ is solution of
\begin{equation}\label{eq:tN0_def}
N_0\,F(t_{N_0}\mid0)=Q_{N_0}\,.
\end{equation}
Since $\Psi$ is decreasing, linearizing around $t_{N_0}$ gives $\tau^{\rm exit}\approx t_{N_0}+G/\Psi'(t_{N_0})$, and
\begin{equation}\label{eq:tau_gumbel}
\taue(N_0)\approx t_{N_0}-\frac{\gamma}{|\Psi'(t_{N_0})|}\,.
\end{equation}
The leading term provides the estimate $\taue\approx t_{N_0}$ \cite{basnayake2019asymptotic,paquin2026stress}; the second term is the first correction. With \eqref{eq:Fshort} and $Ca=1/(2\log(R/\eps))$, the definition \eqref{eq:tN0_def} becomes
\begin{equation}\label{eq:master}
{\;\frac{a}{t_{N_0}}+\log\frac{a}{t_{N_0}}+\frac{V\,t_{N_0}^{\,\nu+1}}{\nu+1}+\log\left(1-\left(\frac{t_{N_0}}{t_k}\right)^{\nu+2}+\frac{t_{N_0}}{a}\right)=L_{N_0}\;}
\end{equation}
with
\begin{equation}\label{eq:LN0}
L_{N_0}=\log\left(\frac{N_0}{2\log(R/\eps)\,Q_{N_0}}\right)\,,
\end{equation}
and
\begin{equation}\label{eq:Psiprime}
|\Psi'(t)|=\frac{a}{t^2}-Vt^\nu+\frac1t+\frac{(\nu+2)\,t^{\nu+1}t_k^{-(\nu+2)}-a^{-1}}{1-(t/t_k)^{\nu+2}+t/a}\,.
\end{equation}
Equation \eqref{eq:master} has a unique solution in $(0,t_k)$ whenever $N_0P_e\gtrsim1$. Without killing its solution is
\begin{equation}\label{eq:W}
t_{N_0}=\frac{a}{W},\qquad W=W\!\left(e^{L_{N_0}}\right)=W\!\left(\frac{N_0}{2\log(R/\eps)\,Q_{N_0}}\right),
\end{equation}
where $W$ is the principal branch of the Lambert function, because $x=a/t_{N_0}$ then solves $x+\log x=L_{N_0}$. For large argument, $W\approx L_{N_0}-\log L_{N_0}$. Since $t_{N_0}/t_k\approx\Lambda/W$, the regimes are controlled by the ratio of the killing strength $\Lambda$ to the logarithmic number of searchers $W$.
\subsection{Regime I: weak killing, $\Lambda\ll W$}
The fastest particles escape long before the killing time, $t_{N_0}\ll t_k$. Neglecting the last term of \eqref{eq:master} and setting $x=a/t_{N_0}$,
\begin{equation}
x+\log x=L_{N_0}-K(a/x)\,.
\end{equation}
At zeroth order $x_0=W$. With $x=W+\delta x$, linearization gives $(1+1/W)\,\delta x=-K(a/W)$, hence
\begin{equation}
t_{N_0}\approx\frac aW+\frac{a\,K(a/W)}{W(W+1)}=\frac aW+\frac{V\,a^{\nu+2}}{(\nu+1)\,W^{\nu+2}(W+1)}\,.
\end{equation}
Using $|\Psi'(t_{N_0})|\approx W(W+1)/a$ in \eqref{eq:tau_gumbel}, we obtain
\begin{equation}\label{eq:regimeI}
\taue(N_0)\approx\frac aW\left(1-\frac{\gamma}{W+1}\right)+\frac{V\,a^{\nu+2}}{(\nu+1)\,W^{\nu+2}(W+1)}\,.
\end{equation}
In terms of the initial parameters, with $W=W\big(N_0/(2\log(R/\eps)\,Q_{N_0})\big)$, Eq.~\eqref{eq:regimeI} reads
\begin{equation}\label{eq:regimeI_explicit}
\taue(N_0)\approx\frac{R^2}{4D\,W}\left(1-\frac{\gamma}{W+1}\right)+\frac{V}{\nu+1}\left(\frac{R^2}{4D}\right)^{\nu+2}\frac{1}{W^{\nu+2}(W+1)}\,.
\end{equation}
In this regime $N_0P_e\gg1$, so that $Q_{N_0}\approx1$. To leading logarithmic order, replacing $W$ by $L=\log\big(N_0/(2\log(R/\eps))\big)$, we obtain
\begin{equation}\label{eq:regimeI_log}
\taue(N_0)\approx\frac{R^2}{4D\,\log\left(\dfrac{N_0}{2\log(R/\eps)}\right)}+\frac{V}{\nu+1}\left(\frac{R^2}{4D}\right)^{\nu+2}\left[\log\left(\frac{N_0}{2\log(R/\eps)}\right)\right]^{-(\nu+3)}\,.
\end{equation}
The first term is the classical fastest time without killing; the second is the correction due to killing.
The relative correction due to killing is
\begin{equation}\label{eq:relcorr}
\frac{\Delta\taue}{a/W}\approx\frac{1}{\nu+1}\left(\frac{\Lambda}{W}\right)^{\nu+2}\,.
\end{equation}
This ratio gives the quantitative meaning of the condition $\Lambda\ll W$ defining regime I: killing modifies the fastest arrival time by a fraction $p\ll1$ only as long as $\Lambda\lesssim W\big((\nu+1)p\big)^{1/(\nu+2)}$. Since the exponent $\nu+2$ is large for $\nu>0$, a progressively recruited degradation remains invisible to the fastest particles up to values of $\Lambda$ close to $W$. This scaling is tested numerically in Sec.~\ref{sec:numerics}.
\subsection{Regime II: intermediate killing, $\Lambda=O(W)$ and $N_0P_e\gg1$}\label{sec:regimeII}
When $\Lambda/W$ is no longer small, the perturbation expansion of regime I fails, but the fastest particle still escapes before the killing time $t_k$. Many particles still succeed, so that $Q_{N_0}\approx1$. In \eqref{eq:master}, the diffusive cost $a/t_{N_0}$ and the cumulative killing $K(t_{N_0})$ are both of order $W$, while the remaining logarithmic terms are of order $\log W$ and are already contained in $W$ for $K=0$. At leading order, the characteristic time is therefore the smallest positive root of
\begin{equation}\label{eq:regII_balance}
\frac{a}{t}+\frac{V\,t^{\nu+1}}{\nu+1}=W\,,
\end{equation}
which balances diffusion against cumulative killing. It reduces to $t=a/W$ without killing.\\
\paragraph{Explicit solution.} Setting $t=(a/W)\,y$, Eq.~\eqref{eq:regII_balance} becomes
\begin{equation}\label{eq:regII_y}
y=1+\epsilon\,y^{\nu+2},\qquad \epsilon=\frac{V\,a^{\nu+1}}{(\nu+1)\,W^{\nu+2}}\,.
\end{equation}
The root with $y\to1$ as $\epsilon\to0$ is obtained explicitly by Lagrange inversion \cite{whittaker1927,flajolet2009} (see Appendix~\ref{app:lagrange}),
\begin{equation}\label{eq:regII_series}
y=\sum_{n=0}^{\infty}c_n\,\epsilon^{\,n},\qquad c_n=\frac{\Gamma\big((\nu+2)n+1\big)}{n!\;\Gamma\big((\nu+1)n+2\big)}\,,
\end{equation}
where the $c_n$ are generalized (Fuss--Catalan) numbers, with $c_0=c_1=1$ and $c_2=\nu+2$. The series converges for
\begin{equation}\label{eq:regII_conv}
\epsilon<\epsilon_c=\frac{(\nu+1)^{\nu+1}}{(\nu+2)^{\nu+2}}\,.
\end{equation}
At $\epsilon=\epsilon_c$ the two positive roots of \eqref{eq:regII_y} merge at $y_c=(\nu+2)/(\nu+1)$, which gives $t_{N_0}=t_k$. The condition \eqref{eq:regII_conv} is the crossover \eqref{eq:Lambdac} with $W$ in place of $L_{N_0}$. Truncating \eqref{eq:regII_series} at $n=1$ recovers the regime I result \eqref{eq:regimeI}, so that \eqref{eq:regII_series} describes regimes I and II with a single formula.

\paragraph{Gumbel correction.} Using $|\Psi'(t)|\approx a/t^2-Vt^{\nu}$ from \eqref{eq:Psiprime}, Eq.~\eqref{eq:tau_gumbel} gives
\begin{equation}\label{eq:regII_gumbel}
\taue(N_0)\approx t_{N_0}-\frac{\gamma\,t_{N_0}^2}{a\left[1-(t_{N_0}/t_k)^{\nu+2}\right]}\,.
\end{equation}
The correction diverges as $t_{N_0}\to t_k$. There the linearization of $\Psi$ fails, which signals the transition to regime III.

\paragraph{Final expression in terms of the initial parameters.} Inserting $a=R^2/(4D)$ and $t_k^{\nu+2}=R^2/(4DV)$, the mean time of the fastest in regime II is
\begin{equation}\label{eq:final_II}
{\;\taue(N_0)\approx t_{N_0}-\frac{4D\,\gamma\,t_{N_0}^{2}}{R^2-4DV\,t_{N_0}^{\nu+2}}\,,\qquad
t_{N_0}=\sum_{n=0}^{\infty}\frac{\Gamma\big((\nu+2)n+1\big)}{n!\;\Gamma\big((\nu+1)n+2\big)}\,
\frac{V^{\,n}}{(\nu+1)^{n}}\,\frac{\big(R^2/4D\big)^{(\nu+1)n+1}}{W^{(\nu+2)n+1}}\;}
\end{equation}
with
\begin{equation}\label{eq:final_II_W}
W=W\!\left(\frac{N_0}{2\log(R/\eps)}\right)\approx\log\frac{N_0}{2\log(R/\eps)}-\log\log\frac{N_0}{2\log(R/\eps)}\,,
\end{equation}
valid for
\begin{equation}\label{eq:final_II_valid}
V<\left(\frac{\nu+1}{\nu+2}\right)^{\nu+2}\left(\frac{4D}{R^2}\right)^{\nu+1}W^{\nu+2}\,.
\end{equation}
For integer exponents the series has a closed form. For a constant rate ($\nu=0$) the $c_n$ are the Catalan numbers and
\begin{equation}\label{eq:final_II_nu0}
t_{N_0}=\frac{W-\sqrt{W^2-R^2V/D}}{2V}\,,
\end{equation}
which is the quadratic relation obtained in \cite{paquin2026stress}. For a linearly increasing rate ($\nu=1$), Eq.~\eqref{eq:regII_balance} is a cubic equation and its smallest positive root is
\begin{equation}\label{eq:final_II_nu1}
t_{N_0}=2\sqrt{\frac{2W}{3V}}\,\cos\!\left[\frac13\arccos\!\left(-\frac{3R^2}{8DW}\sqrt{\frac{3V}{2W}}\right)-\frac{2\pi}{3}\right].
\end{equation}

\paragraph{Explicit expressions in terms of the initial parameters.} In regime II many particles succeed, so that $Q_{N_0}\approx1$, and $W$ depends only on $N_0$ and on the window size through
\begin{equation}\label{eq:calL}
\mathcal{L}=\log\left(\frac{N_0}{2\log(R/\eps)}\right),\qquad
W\approx\mathcal{L}-\log\mathcal{L}+\frac{\log\mathcal{L}}{\mathcal{L}}\,,
\end{equation}
which is the large-argument expansion of the Lambert function. For $N_0=10^4$, $R=2$ and $\eps=\pi/18$, \eqref{eq:calL} gives $W=5.649$, while the exact value is $W=5.648$. Substituting \eqref{eq:calL} into \eqref{eq:final_II_nu0} and \eqref{eq:final_II_nu1}, the characteristic time is given explicitly in terms of $R$, $D$, $\eps$, $V$ and $N_0$.
\noindent\textit{Constant rate ($\nu=0$):}
\begin{equation}\label{eq:final_II_nu0_explicit}
t_{N_0}=\frac{1}{2V}\left[\mathcal{L}-\log\mathcal{L}+\frac{\log\mathcal{L}}{\mathcal{L}}
-\sqrt{\left(\mathcal{L}-\log\mathcal{L}+\frac{\log\mathcal{L}}{\mathcal{L}}\right)^{2}-\frac{R^2V}{D}}\;\right],
\end{equation}
valid for $V<D\,W^2/R^2$. As $V\to0$, \eqref{eq:final_II_nu0_explicit} reduces to the no-killing time $R^2/(4DW)$.
\noindent\textit{Linearly increasing rate ($\nu=1$):}
\begin{equation}\label{eq:final_II_nu1_explicit}
t_{N_0}=2\sqrt{\frac{2W}{3V}}\,\cos\!\left[\frac13\arccos\!\left(-\frac{3R^2}{8D\,W}\sqrt{\frac{3V}{2W}}\right)-\frac{2\pi}{3}\right],\qquad
W=\mathcal{L}-\log\mathcal{L}+\frac{\log\mathcal{L}}{\mathcal{L}}\,,
\end{equation}
valid for $V<128\,D^2W^3/(27R^4)$, which is the condition \eqref{eq:final_II_valid} for $\nu=1$.
\noindent In both cases, and for general $\nu$ with $t_{N_0}$ given by the series \eqref{eq:final_II}, the mean time of the fastest is obtained by adding the Gumbel correction,
\begin{equation}\label{eq:final_II_mean}
\taue(N_0)\approx t_{N_0}-\frac{4D\,\gamma\,t_{N_0}^{2}}{R^2-4DV\,t_{N_0}^{\nu+2}}\,,\qquad \gamma\approx0.5772\,.
\end{equation}
\paragraph{Interpretation and accuracy.} In regime II, $\taue$ increases with $V$, because the early and fast trajectories are the first to be removed by the killing and the surviving fastest particle arrives later. Compared with the quadrature of the exact integral \eqref{eq:EMFPT_integral} for $N_0=10^4$ (parameters of Sec.~\ref{sec:numerics}), Eq.~\eqref{eq:final_II} is accurate to within $5\%$ for $\epsilon/\epsilon_c\lesssim0.6$ and to within $10\%$ up to $\epsilon/\epsilon_c\approx0.9$, for $\nu=-0.5$, $0$ and $1$. Using $L_{N_0}$ instead of $W$ in \eqref{eq:final_II} gives errors of about $20\%$, which shows that the double-logarithmic term in \eqref{eq:final_II_W} cannot be neglected for realistic $N_0$. Closer to the crossover, $t_{N_0}$ should be obtained by solving \eqref{eq:master} numerically.
\subsection{Regime III: strong killing, $N_0P_e\lesssim1$}\label{sec:regimeIII}
\paragraph{Change of structure.} When the expected number of successful particles $N_e=N_0P_e$ is of order one or smaller, Eq.~\eqref{eq:master} has no root below $t_k$, and the extreme-value argument of regimes I--II no longer applies: there are too few successful particles for their minimum to be controlled by the left tail of the success-time distribution. We therefore compute the conditional mean directly, by separating two independent sources of randomness: how many particles succeed, and when each of them arrives.

\paragraph{Step 1: number of successful particles.} Each particle succeeds independently with probability $P_e$, so the number $M$ of successful particles follows a binomial law with parameters $(N_0,P_e)$. In regime III, $P_e\ll1$ and $N_0\gg1$ with $N_0P_e=O(1)$, so that $M$ is Poisson distributed with mean
\begin{equation}
\mu=N_0P_e\,,\qquad \Pr\{M=j\}=e^{-\mu}\frac{\mu^j}{j!}\,.
\end{equation}
Conditioning on at least one success means conditioning on $M\ge1$, which occurs with probability $Q_{N_0}=1-e^{-\mu}$.

\paragraph{Step 2: arrival time of a successful particle.} Given that a particle succeeds, its exit time has the density
\begin{equation}\label{eq:fsucc}
f_{\rm succ}(t)=\frac{e^{-K(t)}J_0(t\mid0)}{P_e}\,.
\end{equation}
The arrival times of the $M$ successful particles are independent and identically distributed with density $f_{\rm succ}$, and independent of $M$. With the short-time flux \eqref{eq:J0short}, $e^{-K(t)}J_0(t\mid0)\propto t^{-1}e^{-g(t)}$, with $g$ defined in \eqref{eq:Fg}, so that
\begin{equation}
f_{\rm succ}(t)\propto\frac1t\,e^{-g(t)},\qquad g(t)=\frac{a}{t}+\frac{V\,t^{\nu+1}}{\nu+1}\,.
\end{equation}

\paragraph{Step 3: expansion of $g$ around $t_k$.} The exponent $g$ is minimal at $t_k$ [Eq.~\eqref{eq:tk}]. We set $t=t_k(1+u)$ and use $a/t_k=\Lambda$ and $Vt_k^{\nu+1}=a/t_k=\Lambda$, which follows from $Vt_k^{\nu+2}=a$. Then
\begin{equation}
g\big(t_k(1+u)\big)=\Lambda\,(1+u)^{-1}+\frac{\Lambda}{\nu+1}\,(1+u)^{\nu+1}\,.
\end{equation}
Expanding both powers to third order in $u$,
\begin{align}
(1+u)^{-1}&=1-u+u^2-u^3+O(u^4)\,,\\
\frac{(1+u)^{\nu+1}}{\nu+1}&=\frac{1}{\nu+1}+u+\frac{\nu}{2}\,u^2+\frac{\nu(\nu-1)}{6}\,u^3+O(u^4)\,,
\end{align}
and adding, the linear terms cancel (since $t_k$ is the minimum of $g$), which gives
\begin{equation}\label{eq:gexp_detail}
g\big(t_k(1+u)\big)=\frac{\nu+2}{\nu+1}\,\Lambda+\frac{(\nu+2)\Lambda}{2}\,u^2+\frac{(\nu-3)(\nu+2)\Lambda}{6}\,u^3+O(\Lambda u^4)\,.
\end{equation}

\paragraph{Step 4: density of $u$.} Changing variables with $dt=t_k\,du$ and using $1/t=1/\big(t_k(1+u)\big)=t_k^{-1}e^{-\log(1+u)}$, the density of $u$ is
\begin{equation}
f(u)\propto\exp\Big(-\frac{u^2}{2\sigma^2}-c\,u^3-u+O(u^2)+O(\Lambda u^4)\Big),
\qquad \sigma^2=\frac{1}{(\nu+2)\Lambda},\qquad c=\frac{(\nu-3)(\nu+2)\Lambda}{6}\,,
\end{equation}
where the term $-u$ comes from the prefactor $1/t$, through $\log(1+u)=u+O(u^2)$. For $\Lambda\gg1$ the density is concentrated in $|u|=O(\sigma)=O(\Lambda^{-1/2})$. There the quadratic term is of order one, while the cubic term $cu^3$ and the linear term $u$ are both of order $\Lambda^{-1/2}$ and can be treated as perturbations. In physical time, the arrival times of successful particles are concentrated around $t_k$ with width
\begin{equation}\label{eq:sigmak}
\sigma_k=t_k\,\sigma=\frac{t_k}{\sqrt{(\nu+2)\Lambda}}\ll t_k\,.
\end{equation}

\paragraph{Step 5: mean arrival time of a single successful particle.} We expand the perturbation, $e^{-cu^3-u}=1-cu^3-u+O(\Lambda^{-1})$, and average with respect to the Gaussian of variance $\sigma^2$, denoted $\langle\cdot\rangle_0$. The odd moments vanish, $\langle u^2\rangle_0=\sigma^2$ and $\langle u^4\rangle_0=3\sigma^4$, so that, to first order in $1/\Lambda$,
\begin{equation}
\langle u\rangle=\frac{\langle u\,(1-u-cu^3)\rangle_0}{\langle 1-u-cu^3\rangle_0}=-\sigma^2-3c\,\sigma^4
=-\frac{1}{(\nu+2)\Lambda}-\frac{\nu-3}{2(\nu+2)\Lambda}=\frac{1-\nu}{2(\nu+2)\Lambda}\,.
\end{equation}
The first contribution comes from the prefactor $1/t$, which favors short times, and the second from the asymmetry of $g$ around its minimum. The shift is positive for $\nu<1$, vanishes for $\nu=1$, and is negative for $\nu>1$. To the same order, each successful arrival time can be written
\begin{equation}\label{eq:u_gauss}
u_i=\langle u\rangle+\sigma Z_i+O(\Lambda^{-1}),\qquad Z_i\sim\mathcal N(0,1)\ \text{i.i.d.},
\end{equation}
where the $O(\Lambda^{-1})$ term is the skewness correction to the shape of the fluctuations.

\begin{figure}[H]
\centering
\includegraphics[width=\textwidth]{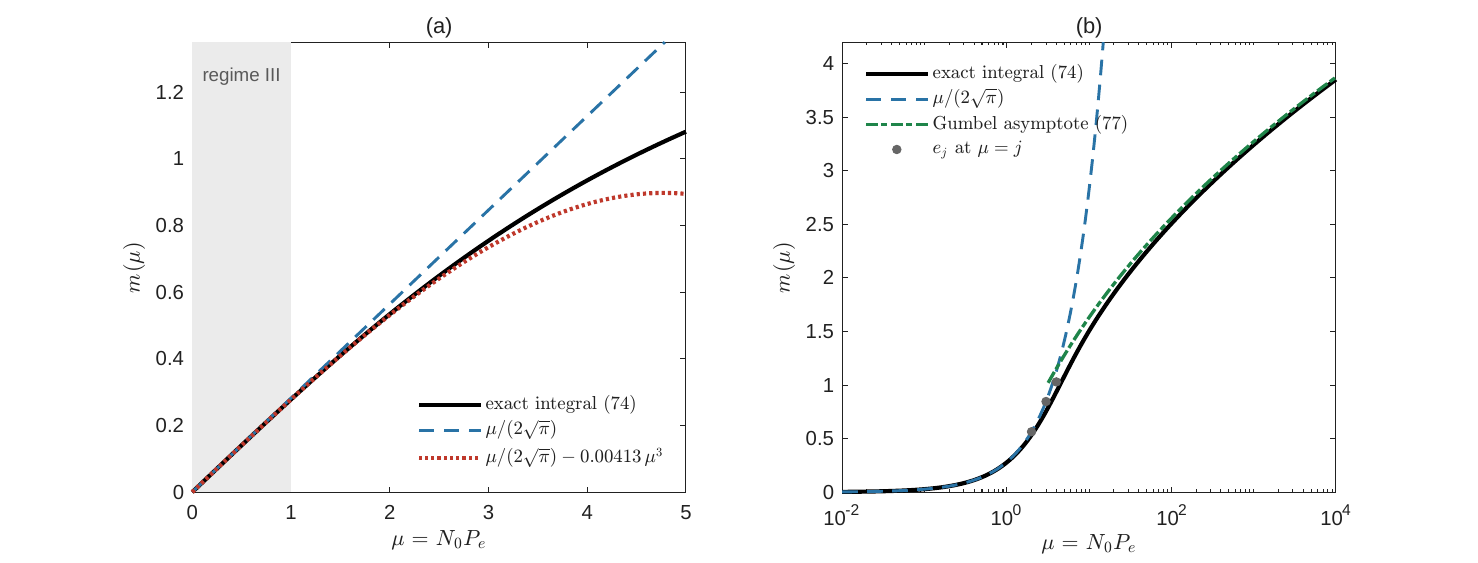}
\caption{\textbf{Correction $m(\mu)$ due to multiple successes in regime III.} (a) Exact integral \eqref{eq:m_integral} (solid), leading term $\mu/(2\sqrt\pi)$ (dashed) and two-term expansion \eqref{eq:m_small} (dotted), as a function of the expected number of successful particles $\mu=N_0P_e$. The shaded area marks regime III, $\mu\lesssim1$, where the two-term expansion is accurate to better than $0.1\%$. (b) Same functions on a logarithmic scale up to $\mu=10^4$, together with the Gumbel asymptote \eqref{eq:m_large} (dash-dotted), which is accurate to $8\%$ at $\mu=10$ and $0.6\%$ at $\mu=10^4$. Dots: expected maximum $e_j=\mathbb{E}[\max_{i\le j}Z_i]$ of exactly $j=2$, $3$, $4$ standard Gaussian variables, placed at $\mu=j$; they lie slightly above the curve because a Poisson number of particles with mean $j$ gives a smaller gain than exactly $j$ particles.}
\label{fig:m_mu}
\end{figure}

\paragraph{Step 6: the first among $M$ successful particles.} The first successful exit occurs at $t_k(1+\min_iu_i)$. Since $\min_iZ_i=-\max_i(-Z_i)$ and $-Z_i$ is also a standard Gaussian, Eq.~\eqref{eq:u_gauss} gives, for a fixed number $M=j\ge1$ of successes,
\begin{equation}
\mathbb{E}\big[\min_{1\le i\le j}u_i\big]=\langle u\rangle-\sigma\,e_j\,,\qquad e_j=\mathbb{E}\Big[\max_{1\le i\le j}Z_i\Big]\,.
\end{equation}
The first values are $e_1=0$, $e_2=1/\sqrt\pi$, $e_3=3/(2\sqrt\pi)$ and $e_4=\frac{3}{\sqrt\pi}\big(\frac12+\frac1\pi\arcsin\frac13\big)\approx1.029$. Averaging over the Poisson law of $M$ conditioned on $M\ge1$, we obtain
\begin{equation}\label{eq:regimeIII}
\taue(N_0)\approx t_k\left[1+\frac{1-\nu}{2(\nu+2)\Lambda}-\frac{m(N_0P_e)}{\sqrt{(\nu+2)\Lambda}}\right],
\qquad
m(\mu)=\frac{1}{1-e^{-\mu}}\sum_{j\ge1}e^{-\mu}\frac{\mu^j}{j!}\,e_j\,.
\end{equation}
\paragraph{Step 7: explicit form of $m(\mu)$.} We write $e_j$ as an integral, using that the density of the maximum of $j$ independent standard Gaussian variables is $j\,\varphi(x)\Phi(x)^{j-1}$, where $\varphi(x)=e^{-x^{2}/2}/\sqrt{2\pi}$ and $\Phi(x)=\int_{-\infty}^{x}\varphi(s)\,ds$ are the density and the distribution function of the standard normal law. Then, 
\begin{equation}
e_j=\int_{-\infty}^{\infty}x\,j\,\varphi(x)\,\Phi(x)^{j-1}\,dx\,.
\end{equation}
Inserting this expression into \eqref{eq:regimeIII} and exchanging sum and integral, the Poisson sum is an exponential series,
\begin{equation}
\sum_{j\ge1}e^{-\mu}\frac{\mu^j}{j!}\,j\,\Phi(x)^{j-1}=\mu\,e^{-\mu}\sum_{j\ge1}\frac{\big(\mu\Phi(x)\big)^{j-1}}{(j-1)!}=\mu\,e^{-\mu[1-\Phi(x)]}\,.
\end{equation}
Hence
\begin{equation}
m(\mu)=\frac{\mu}{1-e^{-\mu}}\int_{-\infty}^{\infty}x\,\varphi(x)\,e^{-\mu[1-\Phi(x)]}\,dx\,.
\end{equation}
Integrating by parts with $x\varphi(x)=-\varphi'(x)$ and $\frac{d}{dx}e^{-\mu[1-\Phi(x)]}=\mu\,\varphi(x)\,e^{-\mu[1-\Phi(x)]}$, the boundary terms vanish and
\begin{equation}\label{eq:m_integral}
{\;m(\mu)=\frac{\mu^2}{1-e^{-\mu}}\int_{-\infty}^{\infty}\varphi(x)^2\,e^{-\mu[1-\Phi(x)]}\,dx\;}
\end{equation}
This single integral replaces the infinite sum and is valid for all $\mu$. For small $\mu$, we expand $e^{-\mu[1-\Phi]}$ and $\mu/(1-e^{-\mu})=1+\mu/2+\mu^2/12+O(\mu^3)$, and use
\begin{equation}
\int\varphi^2\,dx=\frac{1}{2\sqrt\pi}\,,\qquad \int\varphi^2(1-\Phi)\,dx=\frac{1}{4\sqrt\pi}\,,\qquad \int\varphi^2(1-\Phi)^2\,dx=\frac{e_4}{12}\,,
\end{equation}
where the second identity follows from the symmetry $1-\Phi(x)=\Phi(-x)$, and the third from $e_4=4\int x\varphi\Phi^3dx=12\int\varphi^2\Phi^2dx$ by the same integration by parts. The term of order $\mu^2$ cancels exactly, and
\begin{equation}\label{eq:m_small}
m(\mu)=\frac{\mu}{2\sqrt\pi}+\Big(\frac{e_4}{24}-\frac{1}{12\sqrt\pi}\Big)\mu^3+O(\mu^4)
=\frac{\mu}{2\sqrt\pi}-0.00413\,\mu^3+O(\mu^4)\,.
\end{equation}
For $\mu\gg1$, $m(\mu)$ approaches the expected maximum of $\mu$ independent standard Gaussian variables,
\begin{equation}\label{eq:m_large}
m(\mu)\approx\sqrt{2\log\mu}-\frac{\log\log\mu+\log4\pi-2\gamma}{2\sqrt{2\log\mu}}\,,
\end{equation}
which is the Gumbel asymptote of extreme-value theory. The function $m(\mu)$ is shown in Fig.~\ref{fig:m_mu}. It interpolates between a linear growth $\mu/(2\sqrt\pi)$ when at most a few particles succeed and the slow $\sqrt{2\log\mu}$ growth when many particles succeed. The crossover between the two laws occurs for $\mu\approx1$--$3$, where the maximum of $\taue$ is located (Fig.~\ref{fig:brownian_V}).
The two-term formula \eqref{eq:m_small} differs from \eqref{eq:m_integral} by less than $0.1\%$ for $\mu\le1$ and $0.5\%$ for $\mu=2$, which covers regime III. For $\mu\ll1$ the leading term has a simple meaning: at most one particle succeeds with probability close to one, and $m\approx\mu/(2\sqrt\pi)=\Pr\{M=2\mid M\ge1\}\,e_2$ is the gain due to the rare event that two particles succeed.
\paragraph{Final expression in terms of the initial parameters.} With $t_k=(R^2/4DV)^{1/(\nu+2)}$, $\Lambda=V^{1/(\nu+2)}(R^2/4D)^{(\nu+1)/(\nu+2)}$ and the expected number of successful particles obtained from \eqref{eq:Pe_strong},
\begin{equation}\label{eq:mu_explicit}
\mu=N_0P_e\approx\frac{N_0}{2\log(R/\eps)}\sqrt{\frac{2\pi}{(\nu+2)\Lambda}}\exp\left(-\frac{\nu+2}{\nu+1}\,\Lambda\right),
\end{equation}
the mean time of the fastest in regime III is
\begin{equation}\label{eq:regimeIII_explicit}
\taue(N_0)\approx\left(\frac{R^2}{4DV}\right)^{\frac{1}{\nu+2}}\left[1+\frac{1-\nu}{2(\nu+2)\Lambda}-\frac{\mu}{2\sqrt{\pi(\nu+2)\Lambda}}+\frac{0.00413\,\mu^3}{\sqrt{(\nu+2)\Lambda}}\right].
\end{equation}
\paragraph{Interpretation and validity.} To leading order, $\taue\approx t_k$ is independent of $N_0$ and of $\eps$, and decreases with $V$ as $V^{-1/(\nu+2)}$: conditioning on success selects the rare trajectories that reach the window before the killing has acted, and their arrival time is set by the killing clock. The number of particles enters only through the correction $m(\mu)$, which accounts for the possibility of several successes. Equation \eqref{eq:regimeIII_explicit} requires $\Lambda\gg1$, so that the distribution of successful arrival times is narrow and the short-time flux \eqref{eq:J0short} holds at $t_k\ll a$, and $P_e\ll1$, so that the Poisson approximation holds. The neglected terms are of order $\Lambda^{-2}$, together with the skewness correction to the minimum in \eqref{eq:u_gauss}. The latter vanishes when a single particle succeeds and is of order $\mu^2/\Lambda$, because the mean of $Z_{\max}^2-1$ over the conditioned Poisson law is $O(\mu^2)$.

\subsection{Non-monotonic dependence on the killing amplitude}
\begin{figure}[H]
\centering
\includegraphics[width=\textwidth]{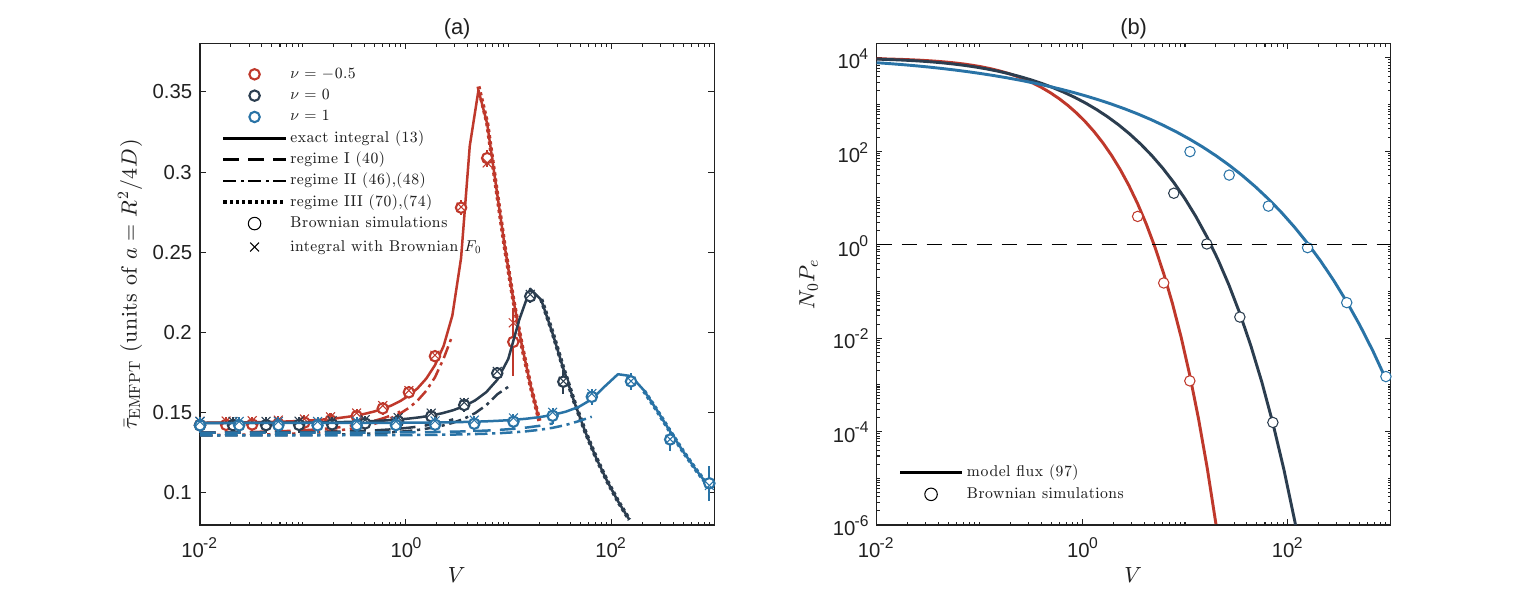}
\caption{\textbf{Brownian simulations of the fastest escape versus killing amplitude.} $N_0=10^4$ particles released at the center of a disk ($R=2$, $D=1$, $\eps=\pi/18$), killing rate $k(t)=Vt^\nu$; $80$ Brownian realizations, each combined with $400$ independent sets of killing times. {\bf (a)} Conditional EMFPT. Circles: Brownian simulations ($\pm2$ standard errors). Crosses: exact integral \eqref{eq:EMFPT_integral} evaluated with the simulated no-killing exit-time distribution. Solid lines: exact integral with the model flux \eqref{eq:J0model}. Dotted lines: regime III, Eq.~\eqref{eq:final_III}. {\bf (b)} Expected number of successful particles $N_0P_e$. The maximum of $\taue$ coincides with $N_0P_e\approx1$.}
\label{fig:brownian_V}
\end{figure}

At fixed $N_0$, $\taue$ increases with $V$ in regimes I--II and decreases in regime III. Its maximum is at the crossover $N_0P_e(V)\approx1$. Using \eqref{eq:Pe_strong}, to logarithmic accuracy, the crossover is at
\begin{equation}\label{eq:Lambdac}
\Lambda_c\approx\frac{\nu+1}{\nu+2}\log\left(\frac{N_0}{2\log(R/\eps)}\right)\,.
\end{equation}
At the crossover, $t_k=a/\Lambda_c\approx\frac{\nu+2}{\nu+1}\,a/W$, which bounds the maximal EMFPT from above.
\paragraph{Non-monotonic dependence on $V$.} To test the maximum of $\taue$, we simulated $80$ independent realizations of $N_0=10^4$ Brownian particles without killing, with the scheme above, and recorded their exit times up to $t=1.5\,a$. Because the killing does not depend on the position, the killed process is recovered by drawing, for each particle, an independent killing time $\tau^k=\big((\nu+1)E/V\big)^{1/(\nu+1)}$ with $E$ a unit exponential variable; a particle succeeds if it exits before $\tau^k$. Each realization is reused with $400$ independent sets of killing times for every value of $(\nu,V)$. Figure~\ref{fig:brownian_V} shows that the simulations confirm the non-monotonic dependence of $\taue$ on $V$ and the position of its maximum at $N_0P_e\approx1$ ($N_0P_e=0.89$, $1.28$ and $1.89$ at the maximum for $\nu=-0.5$, $0$ and $1$). The exact integral \eqref{eq:EMFPT_integral}, evaluated with the no-killing exit-time distribution measured in the same simulations, coincides with the simulated means to within $0.5\%$ over the whole range of $V$, and reproduces the probability $Q_{N_0}$ of at least one success. This confirms that the factorization \eqref{eq:factor} and the extreme-value representation are exact. The residual difference with the theoretical curves comes only from the model flux \eqref{eq:J0model}, which overestimates the early Brownian exits by a factor $\approx1.3$. Since $\taue$ depends on this prefactor only logarithmically, the height of the maximum is predicted to within $4\%$ ($0.336$, $0.222$ and $0.171$ in the simulations versus $0.350$, $0.227$ and $0.174$ with the model). The escape probability $P_e$ is proportional to the prefactor, so the model places the maximum at values of $V$ about $10\%$ too large ($V=4.7$, $15.6$ and $116$ in the simulations versus $5.1$, $17.1$ and $130$). The estimate \eqref{eq:final_Vc} gives $V_c=4.05$, $14.5$ and $131$, within $15\%$ of the simulated maxima.

\subsection{Mean time of the first killing and nature of the first event}\label{sec:firstkill_asympt}
For $N_0\gg1$, the integrand of \eqref{eq:MFPT_kill_integral} is negligible except at short times. There $F_0(t\mid0)\approx Cte^{-a/t}$ is exponentially small, so that $K_c(t\mid0)\approx1-e^{-K(t)}$ up to terms of order $e^{-a/t}$. Since moreover $P_e^{N_0}\to0$,
\begin{equation}
\bar\tau_{\rm kill}(N_0)\approx\int_0^\infty e^{-N_0K(t)}\,dt=\int_0^\infty\exp\left(-\frac{N_0V\,t^{\nu+1}}{\nu+1}\right)dt\,.
\end{equation}
The substitution $w=N_0Vt^{\nu+1}/(\nu+1)$ gives
\begin{equation}\label{eq:tau_kill}
\bar\tau_{\rm kill}(N_0)\approx\Gamma\!\left(\frac{\nu+2}{\nu+1}\right)\left(\frac{\nu+1}{N_0V}\right)^{\frac{1}{\nu+1}}\,.
\end{equation}
For $\nu=0$ this is $1/(N_0V)$, the minimum of $N_0$ independent exponential clocks. The first killing time decays algebraically, as $N_0^{-1/(\nu+1)}$, whereas the first escape decays only as $1/\log N_0$. It is independent of $R$, $D$ and $\eps$: the geometry enters only through corrections of relative order $e^{-a/\bar\tau_{\rm kill}}$.\\
The same short-time reduction applied to \eqref{eq:P_escape_first}, with $S\approx e^{-K}$ and $J_0$ given by \eqref{eq:J0short}, gives
\begin{equation}
\Pr\{\tau^{\rm exit}<\tau^{\rm kill}\}\approx\frac{N_0}{2\log(R/\eps)}\int_0^\infty\frac1t\exp\left(-\frac at-\frac{N_0V\,t^{\nu+1}}{\nu+1}\right)dt\,.
\end{equation}
This integral is the escape probability \eqref{eq:Fg} with $V$ replaced by $N_0V$. Its exponent is minimal at $t^*=\big(a/(N_0V)\big)^{1/(\nu+2)}$, and the Laplace method gives, as in \eqref{eq:Pe_strong},
\begin{equation}\label{eq:P_escape_first_asympt}
\Pr\{\tau^{\rm exit}<\tau^{\rm kill}\}\approx\frac{N_0}{2\log(R/\eps)}\sqrt{\frac{2\pi}{(\nu+2)\Lambda_{N_0}}}\exp\left(-\frac{\nu+2}{\nu+1}\Lambda_{N_0}\right),\qquad \Lambda_{N_0}=\big(N_0V\,a^{\nu+1}\big)^{\frac{1}{\nu+2}}\,.
\end{equation}
For $\nu=0$, $\Lambda_{N_0}=\tfrac R2\sqrt{N_0V/D}$, and \eqref{eq:P_escape_first_asympt} coincides with the formula obtained for a constant rate in \cite{paquin2026stress},
\begin{equation}
\Pr\{\tau^{\rm exit}<\tau^{\rm kill}\}\approx\frac{N_0}{\log(R/\eps)}\sqrt{\frac{\pi}{2R}}\left(\frac{D}{VN_0}\right)^{1/4}\exp\left(-R\sqrt{\frac{VN_0}{D}}\right).
\end{equation}
Both results \eqref{eq:tau_kill} and \eqref{eq:P_escape_first_asympt} require the first killing to occur before any escape is likely. This is the case when
\begin{equation}\label{eq:kill_validity}
\Lambda_{N_0}^{\nu+2}=N_0V\left(\frac{R^2}{4D}\right)^{\nu+1}\gg1\,,
\end{equation}
equivalently $\bar\tau_{\rm kill}\ll R^2/(4D)$. The condition always holds for $N_0$ large enough, since the first killing time decays algebraically in $N_0$. In this limit the first event is a killing with probability exponentially close to one, even when the escape probability $P_e$ of a single particle is close to one. When \eqref{eq:kill_validity} fails, the exact expressions \eqref{eq:MFPT_kill_integral}--\eqref{eq:P_escape_first} must be used.
\section{Summary of asymptotic formulas in the three regimes}\label{sec:final}
We now express all results in terms of $R$, $D$, $\eps$, $V$, $\nu$ and $N_0$. The killing time and strength are
\begin{equation}\label{eq:final_tk}
t_k=\left(\frac{R^2}{4DV}\right)^{\frac{1}{\nu+2}},\qquad
\Lambda=V^{\frac{1}{\nu+2}}\left(\frac{R^2}{4D}\right)^{\frac{\nu+1}{\nu+2}},
\end{equation}
the escape probability is
\begin{equation}\label{eq:final_Pe}
P_e\approx
\begin{cases}
1-\Gamma(\nu+1)\,V\left(\dfrac{R^2}{D}\Big(\log\dfrac R\eps+\dfrac54\Big)\right)^{\nu+1}, & \text{weak killing},\\[4mm]
\dfrac{1}{2\log(R/\eps)}\sqrt{\dfrac{2\pi}{(\nu+2)\Lambda}}\,\exp\left(-\dfrac{\nu+2}{\nu+1}\Lambda\right), & \Lambda\gg1,
\end{cases}
\end{equation}
and the logarithmic number of searchers is
\begin{equation}\label{eq:final_L}
L_{N_0}=\log\left(\frac{N_0}{2\log(R/\eps)\left(1-(1-P_e)^{N_0}\right)}\right),\qquad W=W\big(e^{L_{N_0}}\big)\approx L_{N_0}-\log L_{N_0}+\frac{\log L_{N_0}}{L_{N_0}}\,.
\end{equation}
The three-term expansion of the Lambert function is needed for quantitative predictions. For $N_0=10^4$, $R=2$ and $\eps=\pi/18$, it gives $W=5.861$ (exact value $5.858$), whereas $L_{N_0}-\log L_{N_0}=5.59$.\\
\noindent\textbf{Regime I} (weak killing, $\Lambda\ll W$). From \eqref{eq:regimeI},
\begin{equation}\label{eq:final_I}
\taue(N_0)\approx\frac{R^2}{4D\,W}\left(1-\frac{\gamma}{W+1}\right)+\frac{V}{\nu+1}\left(\frac{R^2}{4D}\right)^{\nu+2}\frac{1}{W^{\nu+2}(W+1)}\,.
\end{equation}
To leading logarithmic order, replacing $W$ by $L_{N_0}$ and $W+1$ by $W$, this becomes
\begin{equation}\label{eq:final_I_log}
\taue(N_0)\approx\frac{R^2}{4D\,L_{N_0}}+\frac{V}{\nu+1}\left(\frac{R^2}{4D}\right)^{\nu+2}\frac{1}{L_{N_0}^{\,\nu+3}}\,.
\end{equation}
Equation~\eqref{eq:final_I_log} shows the scaling with $N_0$, but it underestimates $\taue$ by about $20\%$ for $N_0=10^4$, because the double-logarithmic term contained in $W$ is not negligible. Quantitative predictions require \eqref{eq:final_I}.\\
\noindent\textbf{Regime II} (intermediate killing, $N_0P_e\gg1$). From Sec.~\ref{sec:regimeII},
\begin{equation}\label{eq:summary_II}
\taue(N_0)\approx t_{N_0}-\frac{4D\,\gamma\,t_{N_0}^{2}}{R^2-4DV\,t_{N_0}^{\nu+2}}\,,\qquad
t_{N_0}=\sum_{n=0}^{\infty}\frac{\Gamma\big((\nu+2)n+1\big)}{n!\;\Gamma\big((\nu+1)n+2\big)}\,
\frac{V^{\,n}}{(\nu+1)^{n}}\,\frac{\big(R^2/4D\big)^{(\nu+1)n+1}}{W^{(\nu+2)n+1}}\,,
\end{equation}
valid for $V<\big(\frac{\nu+1}{\nu+2}\big)^{\nu+2}\big(\frac{4D}{R^2}\big)^{\nu+1}W^{\nu+2}$. The series reduces to the closed forms \eqref{eq:final_II_nu0} for $\nu=0$ and \eqref{eq:final_II_nu1} for $\nu=1$, and its first two terms give regime I. Between the end of regime II and the crossover \eqref{eq:final_Vc}, $t_{N_0}$ is the smallest root of \eqref{eq:master}, which must be solved numerically.\\
\noindent\textbf{Regime III} (strong killing, $N_0P_e\lesssim1$). From \eqref{eq:regimeIII},
\begin{equation}\label{eq:final_III}
\taue(N_0)\approx\left(\frac{R^2}{4DV}\right)^{\frac{1}{\nu+2}}\left[1+\frac{1-\nu}{2(\nu+2)}\left(\frac{4D}{R^2}\right)^{\frac{\nu+1}{\nu+2}}V^{-\frac{1}{\nu+2}}-\frac{m(\mu)}{\sqrt{\nu+2}}\left(\frac{4D}{R^2}\right)^{\frac{\nu+1}{2(\nu+2)}}V^{-\frac{1}{2(\nu+2)}}\right],
\end{equation}
where $\mu=N_0P_e$ is the expected number of successful particles, with $P_e$ given by the strong-killing form of \eqref{eq:final_Pe}, and
\begin{equation}\label{eq:final_m}
m(\mu)=\frac{\mu^2}{1-e^{-\mu}}\int_{-\infty}^{\infty}\varphi(x)^2\,e^{-\mu[1-\Phi(x)]}\,dx\approx\frac{\mu}{2\sqrt\pi}-0.00413\,\mu^3\,,\qquad \mu\lesssim2\,.
\end{equation}
\noindent\textbf{Crossover.} The EMFPT is maximal when about one successful particle is expected, $N_0P_e\approx1$, which gives
\begin{equation}\label{eq:final_Vc}
V_c\approx\left(\frac{\nu+1}{\nu+2}\right)^{\nu+2}\left(\frac{4D}{R^2}\right)^{\nu+1}\left[\log\left(\frac{N_0}{2\log(R/\eps)}\right)\right]^{\nu+2}\,.
\end{equation}
\noindent\textbf{First killing.} For $N_0V(R^2/4D)^{\nu+1}\gg1$, the mean time of the first killing and the probability that the first event is an escape are
\begin{equation}\label{eq:final_kill}
\bar\tau_{\rm kill}(N_0)\approx\Gamma\!\left(\frac{\nu+2}{\nu+1}\right)\left(\frac{\nu+1}{N_0V}\right)^{\frac{1}{\nu+1}},\qquad
\Pr\{\tau^{\rm exit}<\tau^{\rm kill}\}\approx\frac{N_0\sqrt{2\pi}}{2\log(R/\eps)\sqrt{(\nu+2)\Lambda_{N_0}}}\,e^{-\frac{\nu+2}{\nu+1}\Lambda_{N_0}}\,,
\end{equation}
with $\Lambda_{N_0}=(N_0V)^{\frac{1}{\nu+2}}\left(\frac{R^2}{4D}\right)^{\frac{\nu+1}{\nu+2}}$.\\
\noindent\textbf{Exit points.} In all regimes, the distribution of exit points of the fastest particle on the window is uniform, as without killing [Eq.~\eqref{eq:rho}].\\
\begin{remark}[\textbf{Constant killing}]
For $\nu=0$, \eqref{eq:final_I_log} gives $\taue\approx\frac{R^2}{4DL_{N_0}}+\frac{V R^4}{16D^2L_{N_0}^3}$. This is the expansion $t_{N_0}=a/L+a^2b/L^3$ obtained for a constant rate $b=V$ in \cite{paquin2026stress}. Its leading term is the law $R^2/\big(4D(L_{N_0}+\alpha)\big)$ of \cite{paquin2026stress}, in which the fitted constant $\alpha$ absorbs the subleading and $V$-dependent terms of \eqref{eq:final_I}. Regime II has the closed form \eqref{eq:final_II_nu0}, and regime III gives $\taue\approx\frac{R}{2\sqrt{DV}}\big(1+\frac{1}{2R}\sqrt{D/V}\big)$ for $N_0P_e\ll1$.
\end{remark}
\begin{remark}[\textbf{Role of the exponent $\nu$}]
The killing correction in regime I decays as $L_{N_0}^{-(\nu+3)}$.
\begin{itemize}
\item For $\nu>0$, a degradation that is recruited progressively is invisible to the fastest particles up to high order in $1/\log N_0$: they escape before the degradation becomes effective.
\item For $-1<\nu<0$, the rate is singular at $t=0$. The correction decays more slowly, and its prefactor $(\nu+1)^{-1}$ diverges as $\nu\to-1^+$, where an initial burst of degradation dominates the statistics.
\item Only the leading behavior of $k(t)$ as $t\to0$ enters \eqref{eq:final_I}. For a general rate $k(t)=Vt^\nu\big(1+O(t^c)\big)$ with $c>0$, \eqref{eq:final_I} holds up to corrections of relative order $t_{N_0}^{\,c}$.
\end{itemize}
\end{remark}
\section{Numerical validation}\label{sec:numerics}
We evaluate the exact integral \eqref{eq:EMFPT_integral} by quadrature. For the no-killing flux we use a normalized density that has the short-time form \eqref{eq:J0short} and the exponential tail of mean $\bar\tau_0$,
\begin{equation}\label{eq:J0model}
J_0(t\mid0)=\frac{t^{-1}\exp\left(-a/t-t/\bar\tau_0\right)}{2K_0\left(2\sqrt{a/\bar\tau_0}\right)}\,.
\end{equation}
Parameters are $R=2$, $D=1$, $\eps=\pi/18$, so that $a=1$, $\log(R/\eps)=2.44$ and $\bar\tau_0\approx14.8$, as in the simulations of \cite{paquin2026stress}. Normalizing \eqref{eq:J0model} replaces the narrow-escape constant $2\log(R/\eps)=4.88$ in \eqref{eq:J0short} by $2K_0(2\sqrt{a/\bar\tau_0})=1.78$. The two values differ because the leading-order flux \eqref{eq:J0short} neglects corrections of order $1/\log(R/\eps)$, which are not small for $\eps=\pi/18$. All asymptotic formulas are compared with the quadrature using the same constant, i.e.\ with $2\log(R/\eps)$ replaced by $1.78$ in $C$, $W$ and $P_e$. Since $\taue$ depends on this constant only through $W$, the choice changes the predicted time by about $10\%$: for $N_0=10^4$ and $V\to0$, Eq.~\eqref{eq:final_I} gives $\taue=0.156$ with $2\log(R/\eps)$ and $0.138$ with $1.78$, while Brownian simulations (Sec.~\ref{sec:brownian}) give $0.143$--$0.145$. Figure~\ref{fig:brownian_V} shows $\taue$ versus $V$ for $N_0=10^4$ and $\nu\in\{-0.5,0,1\}$:
\begin{itemize}
\item Regimes I and II agree with the quadrature to within $3\%$ for $N_0P_e\gtrsim10$. The residual error is the $O(W^{-2})$ Gumbel correction; it decreases to $0.2\%$ at $N_0=10^6$.
\item Regime III is accurate to within $1$--$2\%$ for $N_0P_e\lesssim10^{-2}$.
\item The maximum of $\taue$ occurs at $N_0P_e\approx1$ for all three exponents. It is about $2.5$, $1.6$ and $1.2$ times the no-killing value for $\nu=-0.5$, $0$ and $1$, respectively.
\end{itemize}
The killing-induced shift of $\taue$ in regime I follows the scaling \eqref{eq:relcorr} for all values of $\nu$ tested.

Table~\ref{tab:kill} compares the asymptotic formulas \eqref{eq:final_kill} with quadrature of the exact expressions \eqref{eq:MFPT_kill_integral} and \eqref{eq:P_escape_first}, using the same $J_0$.
\begin{itemize}
\item When the validity condition \eqref{eq:kill_validity} holds, $\bar\tau_{\rm kill}$ is reproduced to within $0.2\%$.
\item In the same regime, the probability that the first event is an escape is reproduced to within $1$--$12\%$ over more than $120$ orders of magnitude. The residual error comes from the algebraic prefactor of the Laplace method.
\item The last row shows that both approximations fail when $\Lambda_{N_0}^{\nu+2}=O(1)$, as expected.
\end{itemize}
\begin{table}[H]
\centering
\renewcommand{\arraystretch}{1.3}
\resizebox{\textwidth}{!}{\begin{tabular}{ccc|c|cc|cc}
\hline
$V$ & $\nu$ & $N_0$ & $\Lambda_{N_0}^{\nu+2}$ & $\bar\tau_{\rm kill}$ (exact) & Eq.~\eqref{eq:tau_kill} & $\Pr\{\text{escape first}\}$ (exact) & Eq.~\eqref{eq:P_escape_first_asympt} \\
\hline
$1$ & $0$ & $10^4$ & $10^4$ & $1.000\times10^{-4}$ & $1.000\times10^{-4}$ & $1.37\times10^{-84}$ & $1.38\times10^{-84}$ \\
$1$ & $-0.5$ & $10^3$ & $10^3$ & $4.99\times10^{-7}$ & $5.00\times10^{-7}$ & $5.91\times10^{-129}$ & $5.91\times10^{-129}$ \\
$10^{-2}$ & $0$ & $10^4$ & $10^2$ & $1.000\times10^{-2}$ & $1.000\times10^{-2}$ & $5.78\times10^{-6}$ & $6.48\times10^{-6}$ \\
$0.1$ & $1$ & $10^4$ & $10^3$ & $3.963\times10^{-2}$ & $3.963\times10^{-2}$ & $7.28\times10^{-4}$ & $7.86\times10^{-4}$ \\
$10^{-3}$ & $1$ & $10^3$ & $1$ & $1.36$ & $1.25$ & $0.98$ & -- \\
\hline
\end{tabular}}
\caption{\textbf{First killing event.} Mean time of the first killing and probability that the first event is an escape: quadrature of the exact expressions \eqref{eq:MFPT_kill_integral}--\eqref{eq:P_escape_first} versus the asymptotic formulas \eqref{eq:final_kill}. Parameters $R=2$, $D=1$, $\eps=\pi/18$ ($a=1$). In the last row the validity condition \eqref{eq:kill_validity} is violated and the Laplace estimate exceeds one. As in Fig.~\ref{fig:brownian_V}, the constant $2\log(R/\eps)$ in Eq.~\eqref{eq:P_escape_first_asympt} is replaced by $1.78$, the normalization of \eqref{eq:J0model}}
\label{tab:kill}
\end{table}
\subsection{Brownian simulations}\label{sec:brownian}
\begin{figure}[H]
\centering
\includegraphics[width=\textwidth]{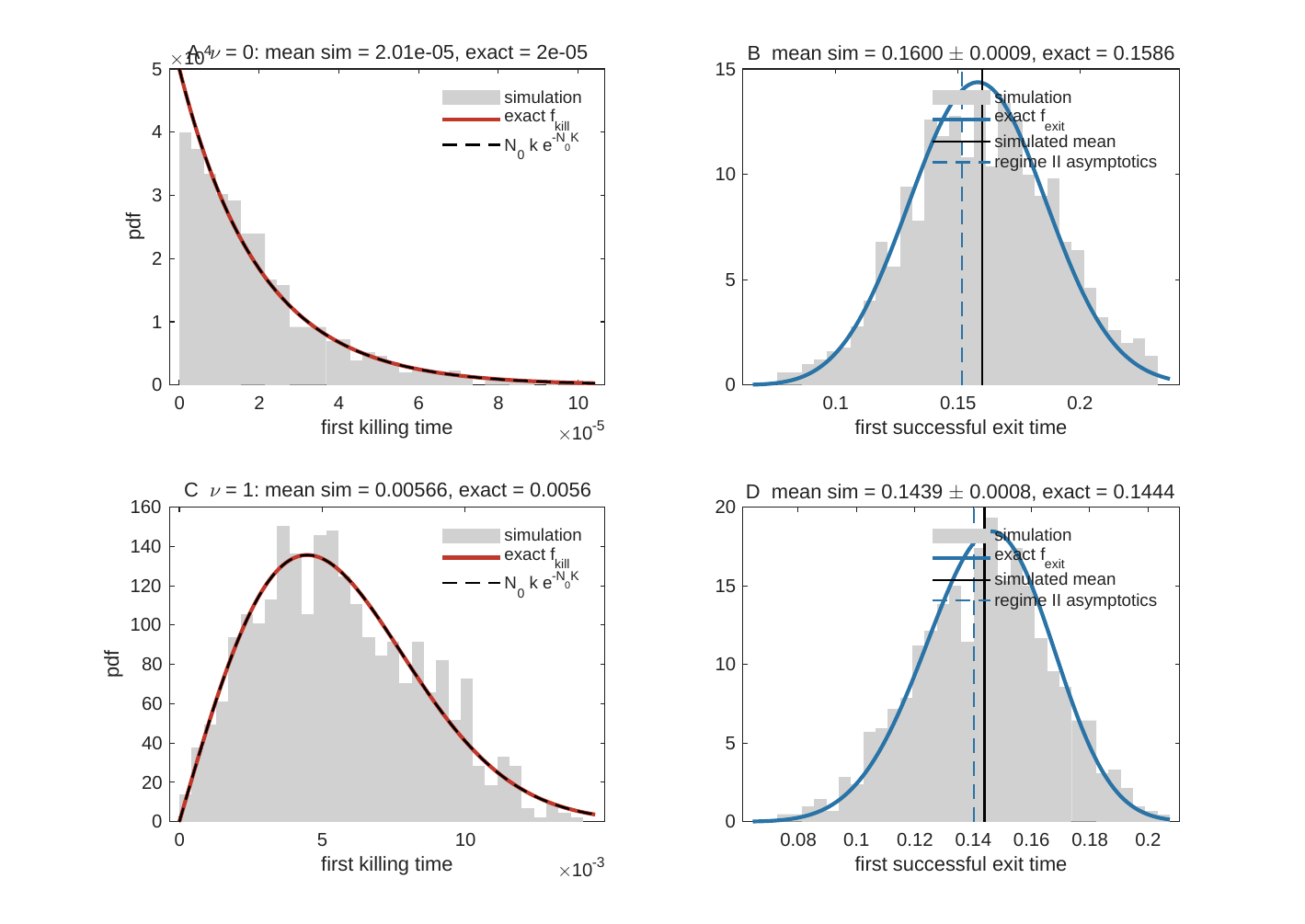}
\caption{\textbf{Brownian simulations versus theory.} $N_0=10^4$ particles released at the center of a disk ($R=2$, $D=1$, $\eps=\pi/18$) with killing rate $k(t)=Vt^\nu$, $V=5$; $10^3$ realizations, $\Delta t=10^{-4}$. Top row: $\nu=0$. Bottom row: $\nu=1$. (A, C) Distribution of the first killing time (histograms) versus the exact density $f_{\rm kill}$ (solid) and the asymptotic Weibull law $N_0k\,e^{-N_0K}$ (dashed). (B, D) Distribution of the first successful exit time, conditioned on at least one success (histograms), versus the exact density $f_{\rm exit}$ (solid). Vertical lines: simulated mean (black) and asymptotic regime-II prediction \eqref{eq:tau_gumbel} (dashed).}
\label{fig:brownian}
\end{figure}

We finally compare the theory with stochastic simulations of $N_0=10^4$ Brownian particles released at the center of the disk. The simulation scheme is as follows.
\begin{enumerate}
\item \textbf{Killing times.} Because the killing does not depend on the position, the killing time of each particle is drawn exactly from $\Pr\{\tau^k>t\}=e^{-K(t)}$, i.e.\ $\tau^k=\big((\nu+1)E/V\big)^{1/(\nu+1)}$ with $E$ a unit exponential variable. A particle is removed at $\tau^k$ if it has not been absorbed before. This avoids any time-step error on the first killing time, which is of order $(N_0V)^{-1/(\nu+1)}$ and can be smaller than the time step.
\item \textbf{Motion.} The positions follow an Euler scheme with time step $\Delta t=10^{-4}$. Particles that cross the circle outside the window are reflected radially.
\item \textbf{Absorption.} A particle that crosses the circle inside the window is absorbed. To remove the $O(\sqrt{\Delta t})$ bias due to crossings that occur between two time steps, a particle that remains inside the disk near the window is also absorbed with the Brownian-bridge probability $\exp(-d_0d_1/(D\Delta t))$, where $d_0$ and $d_1$ are its distances to the boundary at the beginning and at the end of the step \cite{mannella1999absorbing}.
\end{enumerate}
For each realization we record the first killing time and the first successful exit time, and we repeat the procedure over $10^3$ independent realizations.\\
Figure~\ref{fig:brownian} compares the resulting histograms with the exact densities of Sec.~\ref{sec:model},
\begin{equation}
f_{\rm kill}(t)=\frac{N_0\,k(t)\,e^{-K(t)}\big(1-F_0(t)\big)\big(1-K_c(t)\big)^{N_0-1}}{1-P_e^{N_0}},\qquad
f_{\rm exit}(t)=\frac{N_0\,e^{-K(t)}J_0(t)\big(1-F(t)\big)^{N_0-1}}{Q_{N_0}}\,,
\end{equation}
for a constant rate ($\nu=0$) and a linearly increasing rate ($\nu=1$). We conclude here with two points:\\
1- The distribution of the first killing time coincides with the Weibull law $N_0k(t)e^{-N_0K(t)}$, whose mean is \eqref{eq:tau_kill}. The simulated means are $(1.94\pm0.06)\times10^{-5}$ for $\nu=0$ and $(5.62\pm0.09)\times10^{-3}$ for $\nu=1$, compared with $2.00\times10^{-5}$ and $5.60\times10^{-3}$.\\
2-The conditional distribution of the first exit time is well described by the exact density, and the simulated mean agrees with the exact integral \eqref{eq:EMFPT_integral} within statistical error: $0.1600\pm0.0010$ versus $0.1586$ for $\nu=0$, and $0.1446\pm0.0007$ versus $0.1444$ for $\nu=1$ (in units of $a=R^2/4D$). The asymptotic formula of regime II, Eq.~\eqref{eq:tau_gumbel}, underestimates the mean by a few percent, consistent with the $O(W^{-2})$ error found in Sec.~\ref{sec:numerics}.
\section{Discussion}\label{sec:discussion}
We derived here the statistics of the fastest among $N_0$ Brownian particles escaping through a narrow window when the particles are degraded at a uniform, time-dependent rate. For a uniform rate, the killed density factorizes exactly, and the conditional EMFPT \eqref{eq:EMFPT_integral} is an explicit functional of the no-killing flux and of the cumulative killing. The asymptotic analysis of this integral for a power-law rate $k(t)=Vt^\nu$ yields closed-form expressions in terms of the initial parameters (Sec.~\ref{sec:final}), which agree with Brownian simulations (Sec.~\ref{sec:brownian}).\\
A central quantity here is the killing time $t_k=(R^2/4DV)^{1/(\nu+2)}$, at which the diffusive cost of reaching the window balances the cumulative killing. Comparing $t_k$ with the classical fastest time $R^2/(4D\log N_0)$ separates three regimes. When the fastest particles arrive well before $t_k$, killing contributes a correction of order $(\log N_0)^{-(\nu+3)}$, so that a large population buffers the effect of a degradation that is recruited slowly. In the intermediate regime, the balance between diffusion and killing is solved explicitly by a Lagrange series [Eq.~\eqref{eq:summary_II}], whose radius of convergence marks the arrival of the fastest particle at the killing time. When killing is strong enough that fewer than one success is expected, the conditional arrival time is concentrated at $t_k$. To leading order, it is then independent of the initial number $N_0$ of particles and of the window size, and it decreases as killing increases.\\
These results refine the observation that killing slows the fastest arrival at fixed population \cite{paquin2026stress}: this property holds only while $N_0P_e\gg1$. Beyond the crossover \eqref{eq:final_Vc}, the conditional arrival time decreases, through the selection of rare trajectories that outrun the degradation. The delay caused by degradation is therefore bounded: for a given population, it is maximal when about one successful particle is expected, and the maximal arrival time remains below $t_k(V_c)\approx\frac{\nu+2}{\nu+1}$ times the no-killing value. This mechanism complements the acceleration obtained when the number of successful arrivals is held fixed, as expressed in the stress redundancy principle of \cite{paquin2026stress}. It means that a strong, time-dependent degradation can sharpen the timing of rare successful events at the cost of their probability. The first event, however, is almost always a killing: the mean time of the first killing decays as $N_0^{-1/(\nu+1)}$, much faster than the $1/\log N_0$ decay of the first escape, and the probability that an escape comes first is exponentially small in $(N_0V)^{1/(\nu+2)}$ [Eq.~\eqref{eq:final_kill}]. In a large population, the first killing event thus occurs almost immediately after release, whereas in the weak and intermediate regimes the fastest successful particle still arrives on the $1/\log N_0$ time scale. Finally, a uniform degradation, even time-dependent, does not change where the fastest particle exits: only spatially heterogeneous killing can bias the exit point \cite{paquin2026stress}.\\
Possible extensions of this work include degradation rates that depend on both space and time, for which the factorization \eqref{eq:factor} no longer holds and the WKB approach of \cite{paquin2026stress} should be combined with a time-dependent action. Another direction is three-dimensional domains, where the short-time flux has a different algebraic prefactor. Finally, for windows that are not very small, the leading-order prefactor $1/(2\log(R/\eps))$ of the short-time flux should be replaced by a corrected value. Since the arrival time depends on this prefactor only logarithmically, such a correction affects the predictions at the level of $10\%$ but leaves the three regimes and the position of the maximum unchanged.
\appendix
\section{Explicit solution of the regime II balance equation}\label{app:lagrange}
In this appendix we derive the series \eqref{eq:regII_series} for the characteristic time $t_{N_0}$ in regime II, its domain of validity, and its closed forms for $\nu=0$ and $\nu=1$.
\subsection{The equation to solve and the relevant root}
In regime II the characteristic time is the smallest positive root of the balance \eqref{eq:regII_balance},
\begin{equation}\label{eq:app_balance}
\frac{a}{t}+\frac{V\,t^{\nu+1}}{\nu+1}=W\,,\qquad a=\frac{R^2}{4D}\,.
\end{equation}
Without killing ($V=0$) the solution is $t=a/W$. We therefore measure $t$ in units of this no-killing time and set $t=(a/W)\,y$. Multiplying \eqref{eq:app_balance} by $t/a$ gives
\begin{equation}\label{eq:app_y}
y=1+\epsilon\,y^{m},\qquad m=\nu+2>1,\qquad \epsilon=\frac{V\,a^{\nu+1}}{(\nu+1)\,W^{\nu+2}}=\frac{1}{\nu+1}\left(\frac{\Lambda}{W}\right)^{\nu+2}\,,
\end{equation}
where $\Lambda=(Va^{\nu+1})^{1/(\nu+2)}$ is the killing strength \eqref{eq:Lambda}. The dimensionless parameter $\epsilon$ measures the cumulative killing at the no-killing fastest time, relative to the diffusive cost $W$.\\
For small $\epsilon$, Eq.~\eqref{eq:app_y} has two positive roots. The first one satisfies $y\to1$ as $\epsilon\to0$; it is the perturbation of the no-killing solution. The second one satisfies $y\sim\epsilon^{-1/(m-1)}\to\infty$ and corresponds to times $t>t_k$, where $\Psi$ is increasing and the extreme-value construction of Sec.~\ref{sec:asymptotics} does not apply. The characteristic time is the first root, and we write it as $y=1+u$ with $u(\epsilon)\to0$. Equation \eqref{eq:app_y} then becomes
\begin{equation}\label{eq:app_u}
u=\epsilon\,(1+u)^{m}\,.
\end{equation}
The difficulty is that $u$ appears on both sides, so that \eqref{eq:app_u} cannot be solved by elementary operations for general $m$. Lagrange inversion provides its solution as an explicit power series in $\epsilon$.
\subsection{Lagrange inversion theorem}
Let $\phi$ be analytic near $0$ with $\phi(0)\neq0$, and consider
\begin{equation}\label{eq:app_implicit}
w=\epsilon\,\phi(w)\,.
\end{equation}
Since $\epsilon=w/\phi(w)$ has a nonzero derivative at $w=0$, the inverse function theorem guarantees a unique solution $w(\epsilon)$, analytic near $\epsilon=0$ with $w(0)=0$. We write its Taylor expansion as
\begin{equation}
w(\epsilon)=\sum_{n\ge1}w_n\,\epsilon^n,\qquad w_n=\frac{1}{n!}\,\frac{d^{n}w}{d\epsilon^{n}}(0)\,.
\end{equation}
The Lagrange inversion theorem \cite{whittaker1927,flajolet2009} expresses these coefficients through the derivatives of the known function $\phi$ only:
\begin{equation}\label{eq:app_lagrange}
w_n=\frac{1}{n!}\,\frac{d^{\,n-1}}{dw^{\,n-1}}\Big[\phi(w)^n\Big]_{w=0}\,,\qquad n\ge1\,,
\end{equation}
so that
\begin{equation}\label{eq:app_lagrange_series}
w(\epsilon)=\sum_{n\ge1}\frac{\epsilon^n}{n!}\,\frac{d^{\,n-1}}{dw^{\,n-1}}\Big[\phi(w)^n\Big]_{w=0}\,.
\end{equation}
\paragraph{Proof.} By Cauchy's formula for the Taylor coefficients, on a small circle around $\epsilon=0$,
\begin{equation}
w_n=\frac{1}{n!}\,\frac{d^{n}w}{d\epsilon^{n}}(0)=\frac{1}{2\pi i}\oint\frac{w(\epsilon)}{\epsilon^{n+1}}\,d\epsilon
=\frac{1}{2\pi i\,n}\oint\frac{w'(\epsilon)}{\epsilon^{n}}\,d\epsilon\,,
\end{equation}
where we integrated by parts (the boundary term vanishes on a closed contour). We now change variables from $\epsilon$ to $w$: $w'(\epsilon)\,d\epsilon=dw$ and $\epsilon=w/\phi(w)$, so that
\begin{equation}
w_n=\frac{1}{n}\,\frac{1}{2\pi i}\oint\frac{\phi(w)^n}{w^{n}}\,dw
=\frac{1}{n}\,\frac{1}{(n-1)!}\,\frac{d^{\,n-1}}{dw^{\,n-1}}\Big[\phi(w)^n\Big]_{w=0}\,,
\end{equation}
where the last equality is Cauchy's formula for the derivative of order $n-1$ of $\phi^n$. Since $n\,(n-1)!=n!$, this is \eqref{eq:app_lagrange}. $\square$ The point of the theorem is that the unknown function $w(\epsilon)$ has disappeared from the right-hand side of \eqref{eq:app_lagrange}: it is enough to differentiate the known function $\phi^n$.
\subsection{Application: coefficients of the series}
Equation \eqref{eq:app_u} has the form \eqref{eq:app_implicit} with $w=u$ and $\phi(u)=(1+u)^m$, and $\phi(0)=1\neq0$. We need the derivative of order $n-1$ of $\phi(u)^n=(1+u)^{mn}$. Differentiating $n-1$ times a power of $(1+u)$ gives
\begin{equation}
\frac{d^{\,n-1}}{du^{\,n-1}}(1+u)^{mn}=mn\,(mn-1)\cdots\big(mn-n+2\big)\,(1+u)^{mn-n+1}\,,
\end{equation}
a product of $n-1$ factors that is valid for any real exponent $mn$. At $u=0$ this product is a ratio of Gamma functions,
\begin{equation}
\frac{d^{\,n-1}}{du^{\,n-1}}(1+u)^{mn}\Big|_{u=0}=\frac{\Gamma(mn+1)}{\Gamma(mn-n+2)}=\frac{\Gamma(mn+1)}{\Gamma\big((m-1)n+2\big)}\,.
\end{equation}
Inserting this result into \eqref{eq:app_lagrange} gives the Taylor coefficients of $u$,
\begin{equation}
u_n=\frac{1}{n!}\,\frac{\Gamma(mn+1)}{\Gamma\big((m-1)n+2\big)}\,.
\end{equation}
Adding $y=1+u$ and returning to $m=\nu+2$, we obtain
\begin{equation}\label{eq:app_series}
y=\sum_{n=0}^{\infty}c_n\,\epsilon^n,\qquad c_n=\frac{\Gamma\big((\nu+2)n+1\big)}{n!\;\Gamma\big((\nu+1)n+2\big)}\,,
\end{equation}
which is Eq.~\eqref{eq:regII_series}.  The first coefficients are
\begin{equation}\label{eq:app_firstterms}
c_0=1,\qquad c_1=1,\qquad c_2=m=\nu+2,\qquad c_3=\frac{m(3m-1)}{2}=\frac{(\nu+2)(3\nu+5)}{2}\,.
\end{equation}
\paragraph{Direct check.} The first terms can be verified without the theorem, by inserting $u=\epsilon+\alpha_2\epsilon^2+\alpha_3\epsilon^3+O(\epsilon^4)$ into \eqref{eq:app_u}. Expanding $(1+u)^m=1+mu+\tfrac{m(m-1)}{2}u^2+O(u^3)$,
\begin{equation}
\epsilon(1+u)^m=\epsilon+m\,\epsilon^2+\Big(m\,\alpha_2+\frac{m(m-1)}{2}\Big)\epsilon^3+O(\epsilon^4)\,.
\end{equation}
Identifying the powers of $\epsilon$ with the left-hand side gives $\alpha_2=m$ and $\alpha_3=m^2+\tfrac{m(m-1)}{2}=\tfrac{m(3m-1)}{2}$, in agreement with \eqref{eq:app_firstterms}. Lagrange inversion gives all coefficients at once, whereas this iteration becomes rapidly cumbersome.
\paragraph{Physical reading of the first terms.} Returning to $t_{N_0}=(a/W)\,y$,
\begin{equation}
t_{N_0}=\frac{a}{W}\Big[1+\epsilon+(\nu+2)\,\epsilon^2+\dots\Big]\,.
\end{equation}
The term $n=0$ is the no-killing time, the term $n=1$ is the regime I correction \eqref{eq:regimeI}, and the terms $n\ge2$ account for the fact that killing delays the fastest particle, which in turn experiences more killing. In this sense the series resums the feedback of killing on the arrival time.

\subsection{Radius of convergence and boundary with regime III}
The coefficients $c_n$ grow geometrically. Using $\Gamma(x+1)=x\,\Gamma(x)$, their ratio is a rational function of $n$, and Stirling's formula gives
\begin{equation}
\lim_{n\to\infty}\frac{c_{n+1}}{c_n}=\frac{m^m}{(m-1)^{m-1}}\,.
\end{equation}
By the ratio test, the series \eqref{eq:app_series} converges for
\begin{equation}\label{eq:app_epsc}
\epsilon<\epsilon_c=\frac{(m-1)^{m-1}}{m^m}=\frac{(\nu+1)^{\nu+1}}{(\nu+2)^{\nu+2}}\,,
\end{equation}
and diverges beyond. More precisely $c_n\sim\kappa_m\,n^{-3/2}\,\epsilon_c^{-n}$ with $\kappa_m$ a constant, so that the series also converges at $\epsilon=\epsilon_c$. The same value has a direct interpretation. Writing \eqref{eq:app_u} as $\epsilon=u/(1+u)^m$, the function $\epsilon(u)$ increases from $0$, reaches a maximum and then decreases, since
\begin{equation}
\frac{d\epsilon}{du}=\frac{1-(m-1)u}{(1+u)^{m+1}}\,.
\end{equation}
The maximum is reached at $u_c=1/(m-1)$, and its value is $\epsilon(u_c)=\epsilon_c$. For $\epsilon<\epsilon_c$ the equation has two positive roots on either side of $u_c$, and the series gives the smaller one. At $\epsilon=\epsilon_c$ the two roots merge, and for $\epsilon>\epsilon_c$ there is no positive root: Eq.~\eqref{eq:app_balance} has no solution. At the merging point,
\begin{equation}
y_c=1+u_c=\frac{\nu+2}{\nu+1}\,,\qquad t_{N_0}=\frac{a}{W}\,\frac{\nu+2}{\nu+1}=t_k\,,
\end{equation}
where the last equality uses $\epsilon=\epsilon_c$, i.e.\ $\Lambda/W=(\nu+1)/(\nu+2)$ by \eqref{eq:app_y}, and $t_k=a/\Lambda$. Hence, in terms of the physical parameters,
\begin{equation}
\frac{\epsilon}{\epsilon_c}=\left(\frac{\nu+2}{\nu+1}\,\frac{\Lambda}{W}\right)^{\nu+2}\,,
\end{equation}
and the series converges as long as the fastest particle arrives before the killing time $t_k$. Its radius of convergence is exactly the boundary between regimes II and III, where the expected number of successful particles is of order one.
\paragraph{Truncation in practice.} Since $c_n\epsilon^n\sim\kappa_m\,n^{-3/2}(\epsilon/\epsilon_c)^n$, the truncation error after $n$ terms decays geometrically. For $\epsilon/\epsilon_c\le1/2$, ten terms give a relative accuracy better than $10^{-4}$. Close to $\epsilon_c$, the convergence is slow, and it is simpler to solve \eqref{eq:app_balance} numerically.
\subsection{Closed forms for $\nu=0$ and $\nu=1$}
\paragraph{Constant rate, $\nu=0$ ($m=2$).} The coefficients are the Catalan numbers $c_n=\binom{2n}{n}/(n+1)=1,1,2,5,14,\dots$, and Eq.~\eqref{eq:app_y} is the quadratic equation $\epsilon y^2-y+1=0$. The root that tends to $1$ as $\epsilon\to0$ is
\begin{equation}
y=\frac{1-\sqrt{1-4\epsilon}}{2\epsilon}\,,\qquad \epsilon=\frac{aV}{W^2}\,,
\end{equation}
since the other root behaves as $1/\epsilon$. With $t_{N_0}=(a/W)\,y$ and $4aV=R^2V/D$, this gives
\begin{equation}
t_{N_0}=\frac{W-\sqrt{W^2-R^2V/D}}{2V}\,,
\end{equation}
which is Eq.~\eqref{eq:final_II_nu0}. The condition $\epsilon<\epsilon_c=1/4$ is the positivity of the discriminant, $W^2>R^2V/D$.
\paragraph{Linear rate, $\nu=1$ ($m=3$).} The coefficients are $c_n=\binom{3n}{n}/(2n+1)=1,1,3,12,55,\dots$, and Eq.~\eqref{eq:app_balance} becomes, after multiplication by $2t/V$, the depressed cubic
\begin{equation}
t^3+p\,t+q=0,\qquad p=-\frac{2W}{V},\qquad q=\frac{2a}{V}\,.
\end{equation}
Writing $t=2\sqrt{-p/3}\,\cos\theta$ and using $4\cos^3\theta-3\cos\theta=\cos3\theta$, the cubic reduces to
\begin{equation}
\cos3\theta=\frac{3q}{2p}\sqrt{-\frac3p}=-\frac{3a}{2W}\sqrt{\frac{3V}{2W}}\,.
\end{equation}
The right-hand side has modulus $\sqrt{27\epsilon/4}$, with $\epsilon=aV\!/(2W^3)\cdot a$ from \eqref{eq:app_y}, so that three real roots exist exactly when $\epsilon\le4/27=\epsilon_c$. They are $\theta_j=\tfrac13\arccos(\cdot)-2\pi j/3$, $j=0,1,2$. The root $j=2$ is negative, $j=0$ is the large root beyond $t_k$, and $j=1$ is the characteristic time,
\begin{equation}
t_{N_0}=2\sqrt{\frac{2W}{3V}}\,\cos\!\left[\frac13\arccos\!\left(-\frac{3R^2}{8DW}\sqrt{\frac{3V}{2W}}\right)-\frac{2\pi}{3}\right],
\end{equation}
which is Eq.~\eqref{eq:final_II_nu1}. We verified numerically that it coincides with the sum of the series \eqref{eq:app_series} to machine precision.
\section*{DATA AVAILABILITY}
The MATLAB codes used for the stochastic simulations and the numerical evaluation of the exact integral representations are available upon request.
\begin{acknowledgments}
D.~H.\ was supported by the European Research Council (ERC) under the European Union's Horizon 2020 Research and Innovation Program (grant agreement No 882673).
\end{acknowledgments}
\bibliographystyle{apsrev4-2}
\bibliography{refs_timedep_killing}
\end{document}